\documentclass[pdflatex, sn-mathphys-num]{sn-jnl}

\usepackage{graphicx}%
\usepackage{multirow}%
\usepackage{amsmath,amssymb,amsfonts}%
\usepackage{amsthm}%
\usepackage{mathrsfs}%
\usepackage[title]{appendix}%
\usepackage{xcolor}%
\usepackage{textcomp}%
\usepackage{manyfoot}%
\usepackage{booktabs}%
\usepackage{algorithm}%
\usepackage{algorithmicx}%
\usepackage{algpseudocode}%
\usepackage{listings}%
\usepackage{natbib}
\usepackage{array}
\usepackage{tabularx}
\usepackage{subfig}
\theoremstyle{thmstyleone}%

\theoremstyle{thmstyletwo}%

\theoremstyle{thmstylethree}%

\usepackage{setspace}
\definecolor{codegreen}{rgb}{0,0.6,0}
\definecolor{codegray}{rgb}{0.5,0.5,0.5}
\definecolor{codeblu}{RGB}{25, 56, 252}
\definecolor{backcolour}{RGB}{245, 245, 245}

\usepackage[labelsep=space]{caption}
\lstdefinestyle{mystyle}{
    basicstyle=\small\ttfamily,
    backgroundcolor=\color{backcolour},   
    commentstyle=\color{codegreen},
    keywordstyle=\color{black},
    numberstyle=\tiny\color{codegray},
    stringstyle=\color{black},
    breakatwhitespace=false,         
    breaklines=true,                 
    captionpos=b,                    
    keepspaces=true,                 
    numbers=left,                    
    numbersep=5pt,                  
    showspaces=false,                
    showstringspaces=false,
    showtabs=false,                  
    tabsize=2
}

\begin{document}

\title{A Bayesian Factor Model with Spatially Varying Loadings for Environmental Vulnerability Assessment}


\author*[1]{\fnm{Marika} \sur{D'Agostini}\orcid{https://orcid.org/0000-0001-9998-8896}}\email{marika.dagostini2@unibo.it}

\author[1]{\fnm{Massimo} \sur{Ventrucci}\orcid{https://orcid.org/0000-0001-6903-2076}}\email{massimo.ventrucci@unibo.it}

\author[2]{\fnm{Andrea} \sur{Ranzi}\orcid{https://orcid.org/0000-0002-0037-9167}}\email{aranzi@arpae.it}

\affil[1]{\orgdiv{Department of Statistical Sciences ``Paolo Fortunati"}, \newline \orgname{University of Bologna}, \orgaddress{ 
\city{Bologna}, 
\country{Italy}}}

\affil[2]{\orgdiv{Environmental Health Reference Centre}, \orgname{Regional Agency for Prevention, Environment and Energy of Emilia-Romagna}, \newline \orgaddress{ 
\city{Modena},  
\country{Italy}}}



\abstract{Environmental urban vulnerability can be assessed through composite indicators summarising multiple environmental pressures. Standard global weighting methods use the same weights throughout the study area, even when the relationships between individual indicators and cumulative environmental pressures vary locally. We propose a Bayesian spatial one-factor model that estimates a single area-wide index on a common scale and uses spatially varying loadings to show which indicators are more strongly associated with the index in different parts of the study area. An anchor loading sets the common scale, and each non-reference loading is decomposed into an area-wide component and a local deviation. Spatial dependence in both the latent factor and the loading deviations is represented through intrinsic conditional autoregressive (ICAR) priors, and Bayesian inference is performed using integrated nested Laplace approximations (INLA). The proposed framework is applied to construct an environmental vulnerability index in the municipality of Bologna, Italy, using 18 environmental variables observed across 185 1km$^2$ cells. The estimated loadings reveal spatial heterogeneity in the associations between individual indicators and the latent factor. A simulation study complements the empirical analysis, showing that allowing spatially varying loadings improves the recovery of heterogeneous measurement relationships, whereas improvements in latent-factor recovery are less consistent.}

\maketitle

\keywords{Bayesian spatial factor analysis; Spatially varying loadings; INLA; inlabru; Spatial composite indicators; Environmental vulnerability.}

\section{Introduction}\label{sec:intro}

Composite indicators are widely used to represent multidimensional phenomena that cannot be directly observed, particularly in environmental, social and geographical applications \cite{Nardo2005ToolsBuilding,OECD2008HandbookGuide}. By combining several observed variables into a single measure, they provide a summary of complex conditions and facilitate comparisons across spatial units \cite{Cutter2003SocialHazards}. Their construction nevertheless requires assumptions about the contribution of individual variables to the underlying phenomenon. In spatial applications, a further question is whether these contributions can reasonably be considered constant throughout the study area.

Environmental urban vulnerability provides an example of this problem. It encompasses several interrelated dimensions that may exhibit different spatial patterns. In this study, the term refers specifically to the cumulative distribution of environmental pressures and adverse physical conditions within an urban area, rather than to broader notions of vulnerability that also include social susceptibility and adaptive capacity \cite{IPCC2022SummaryPolicymakers}. Constructing an indicator for this dimension requires combining environmental variables while accounting for their spatial dependence and potentially different relationships with the underlying construct.

Conventional composite indicators are commonly obtained through predetermined weighting schemes or data-driven methods such as principal component analysis (PCA) \cite{OECD2008HandbookGuide,Cutter2003SocialHazards}. In their standard formulations, these approaches apply the same weights across spatial units and provide point estimates of the resulting scores, without directly accounting for uncertainty in an underlying latent construct. Geographically weighted PCA (GWPCA) relaxes the assumption of spatially constant coefficients by estimating local covariance structures \cite{Harris2011GeographicallyAnalysis}. However, local components may differ in orientation and interpretation, complicating their use as a single, spatially comparable index. Although uncertainty can be investigated through resampling or sensitivity analysis, it is not directly represented in the usual PCA formulation.

Latent factor models provide a probabilistic framework for representing a common unobserved dimension through multiple observed variables \cite{Bartholomew2011LatentAnalysis}. Factor loadings describe the association of each variable with the latent construct, while residual terms account for variation not explained by the common factor. Bayesian estimation additionally allows uncertainty in the latent scores and measurement parameters to be quantified \cite{Lopes2004BayesianAnalysis}. When the observations are geographically referenced, spatial dependence can be introduced through the latent process, reflecting the tendency of nearby units to share similar underlying conditions.

Spatial factor models have been developed in several settings to accommodate dependence across both variables and locations \cite{Christensen2002LatentData,Wang2003GeneralizedModel}. Hogan and Tchernis \cite{Hogan2004BayesianData} used a Bayesian spatial factor model with conditional autoregressive priors to estimate an area-level deprivation index. Related spatio-temporal models have addressed other questions, including the joint evolution of environmental variables \cite{Ippoliti2012SpaceTimeVariables}, spatial variation in U.S. housing prices \cite{Valentini2013ModelingModels}, and the short-term effects of air pollution on health \cite{Gamerman2022AHealth}. These studies motivate modelling spatial variation in both latent processes and their relationships with observed variables.

For composite indicator construction, allowing the factor loadings to vary spatially introduces an important interpretative issue, since differences between locations may arise from variation in the latent construct itself or in its relationships with the observed indicators. When both the factor and its loadings vary spatially, identification also requires particular attention, as their multiplicative relationship permits location-specific rescaling. A common reference scale is therefore needed if the estimated factor scores are to be compared across spatial units.

Our main contribution is a Bayesian spatial factor modelling approach that estimates a single area-wide index of cumulative environmental pressures on a common scale and shows how the associations between individual indicators and the index vary across the city. The factor scores show where cumulative environmental pressures are higher. The local loadings show which indicators are more strongly associated with the index in different parts of the city. We use joint posterior samples to summarise the relative strength of these associations and to estimate the probability that each area ranks among the highest or lowest. The rank probabilities help distinguish areas that consistently rank high from those whose priority is more uncertain.

Building on existing spatial factor models, including that of Murphy et al. \cite{Murphy2026TheSyndemic} for modelling the opioid syndemic, we express the loading of each non-anchor indicator as the sum of a global component and a spatially structured deviation. This parameterisation distinguishes the area-wide association of each indicator with the latent factor from its local variation, while an anchoring constraint fixes the scale and orientation of the factor. Spatial dependence in both the latent factor and the loading deviations is accounted for through intrinsic conditional autoregressive (ICAR) priors \cite{Besag1974SpatialSystems}.

We also provide a reproducible implementation in \texttt{inlabru} that uses integrated nested Laplace approximations (INLA) to fit the model with the non-linear predictor arising from the product of the latent factor and the spatially varying loadings \cite{Rue2009ApproximateApproximations,Bachl2019Inlabru:Data}. A tutorial describing the model implementation is provided in Appendix~\ref{app:tutorial}, and the R code is available in a public GitHub repository (\url{https://github.com/marika-dagostini/bhlm-vulnerability-index}). The repository also includes a web application for the interactive visualisation of the main spatial results.

The proposed model is then applied to the municipality of Bologna, Italy, where the environmental vulnerability index is constructed using 18 environmental variables observed on a regular grid of 185 cells of $1\,\mathrm{km}^2$. To assess the consequences of allowing the measurement structure to vary spatially, we compare the proposed model with a specification in which the loadings are spatially constant. A simulation study complements the empirical analysis by examining the recovery of the latent factor and the loading surfaces under different data-generating conditions. The simulations show that spatially varying loadings improve recovery of heterogeneous indicator--factor relationships, with smaller and less consistent gains in recovery of the latent factor itself.

The remainder of the paper is organised as follows. Section~\ref{sec:data} introduces the case study and describes the environmental data used to construct the vulnerability index. Section~\ref{sec:model} presents the Bayesian spatial factor model, its prior specification and computational implementation. The empirical results are reported in Section~\ref{sec:application}, followed by the simulation study in Section~\ref{sec:sim}. Section~\ref{sec:disc} discusses the findings, methodological limitations, and future work.

\section{Motivating Example}\label{sec:data}

\begin{figure}
    \centering
    \includegraphics[width=\linewidth]{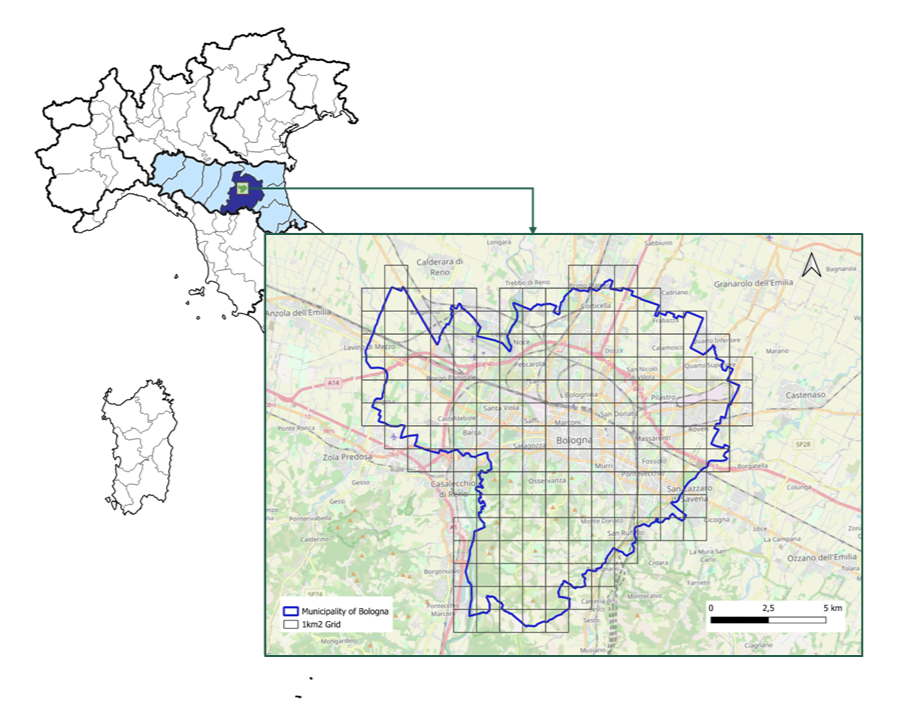}
    \caption{Location of the municipality of Bologna, Italy, and the 185 spatial units defined by the $1\,\mathrm{km}\times1\,\mathrm{km}$ grid. Basemap: \copyright{} OpenStreetMap contributors}
    \label{fig:study-area}
\end{figure}

The motivating application of this study is the construction of an environmental vulnerability index for the municipality of Bologna, Italy, in collaboration with the Regional Agency for Prevention, Environment and Energy of Emilia-Romagna (ARPAE). The aim is to obtain a single measure of cumulative environmental pressures that allows comparisons across different areas of the municipality and can be used as an exposure variable in subsequent epidemiological studies investigating the association between environmental vulnerability and health outcomes. At the same time, we aim to investigate how individual environmental variables relate to vulnerability at the local level.

This second objective arises from the spatial heterogeneity of environmental conditions within the municipality. For instance, high surface temperatures, soil sealing and traffic-related pollution may characterise densely urbanised areas, while flood exposure may be more relevant in other parts of the municipality. The associations between individual environmental variables and the underlying vulnerability construct may therefore differ across spatial units, motivating an approach that allows for spatial variation in the measurement relationships while retaining a common scale for comparisons.

To construct the index, we consider 18 environmental indicators describing land use, soil sealing, surface temperature, air pollution, flooding, environmental noise, road networks and vegetation (Table~\ref{tab:evi_variables}). The selection of these variables was informed by the environmental and climatic vulnerability index developed for Rome by Badaloni et al. \cite{Badaloni2023ARome} and adapted in consultation with ARPAE experts. Consistent with the definition of environmental vulnerability adopted in this study, the selected variables characterise environmental pressures and adverse physical conditions, without accounting for social susceptibility or adaptive capacity.

To combine measurements obtained from different data sources, all environmental variables were referred to the $1\,\mathrm{km}\times1\,\mathrm{km}$ grid used for ARPAE air-pollution maps. The study area comprises the $N=185$ grid cells intersecting the 2025 municipal boundary of Bologna \cite{ISTAT2025ConfiniStatistici} (Figure~\ref{fig:study-area}).

Although the variables share a common spatial support, they differ in their temporal coverage, as reported in Table~\ref{tab:evi_variables}. Some describe environmental conditions in a specific year, while others summarise measurements or events over longer observation periods. The resulting vulnerability index should therefore be interpreted as a spatial summary of environmental conditions over the available periods rather than as a contemporaneous representation of all environmental pressures. Details of the data sources and preprocessing steps are provided in Appendix~\ref{app:data}, while the spatial distributions of the environmental variables are shown in Figure~\ref{fig:envs-vars}.

Before estimation, each indicator was centred and divided by its sample standard deviation across the 185 cells. The urban-area share was selected as the anchor variable since it provides a direct measure of the degree of urbanisation and an interpretable reference for the environmental pressures associated with urban development.

\begin{table}[htbp]
\centering
\caption{Environmental indicators used in the Bologna application, with their original measurement units, sources and temporal coverage}
\label{tab:evi_variables}
\begin{tabularx}{\textwidth}{@{}r>{\raggedright\arraybackslash}Xll>{\raggedright\arraybackslash}p{2.6cm}@{}}
\toprule
$k$ & Indicator & Unit & Source & Period \\
\midrule
1 & Urban areas & \% & ISPRA & 2023 \\
2 & Rural areas & \% & ISPRA & 2023 \\
3 & Imperviousness & \% & ISPRA & 2018 \\
4 & Land surface temperature & $^\circ$C & Landsat 8 & 2013--2025 \\
\addlinespace
5 & PM$_{10}$ & $\mu$g/m$^3$ & ARPAE & 2009--2017, 2023 \\
6 & PM$_{2.5}$ & $\mu$g/m$^3$ & ARPAE & 2009--2017, 2023 \\
7 & NO$_2$ & $\mu$g/m$^3$ & ARPAE & 2016--2019 \\
8 & O$_3$ & $\mu$g/m$^3$ & ARPAE & 2016--2019 \\
\addlinespace
9 & Observed flood exposure & km$^2$ & Emilia-Romagna Region & 2023--2024 \\
10 & Low hydraulic-hazard area & \% & Emilia-Romagna Region & 2022 \\
11 & Environmental noise & dB(A) & AIRIS S.r.l. & 2022 \\
\addlinespace
12 & Highway density & m/km$^2$ & OpenStreetMap & 2025 \\
13 & Primary road density & m/km$^2$ & OpenStreetMap & 2025 \\
14 & Secondary road density & m/km$^2$ & OpenStreetMap & 2025 \\
15 & Local road density & m/km$^2$ & OpenStreetMap & 2025 \\
\addlinespace
16 & NDVI & -- & Landsat 8 & 2013--2025 \\
17 & LAI & -- & MODIS MCD15A3H & 2013--2025 \\
18 & Green space per inhabitant & m$^2$/person & OpenStreetMap; WorldPop & 2025 \\
\bottomrule
\end{tabularx}
\end{table}

\begin{figure}[H]
    \centering
    \includegraphics[width=\textwidth]{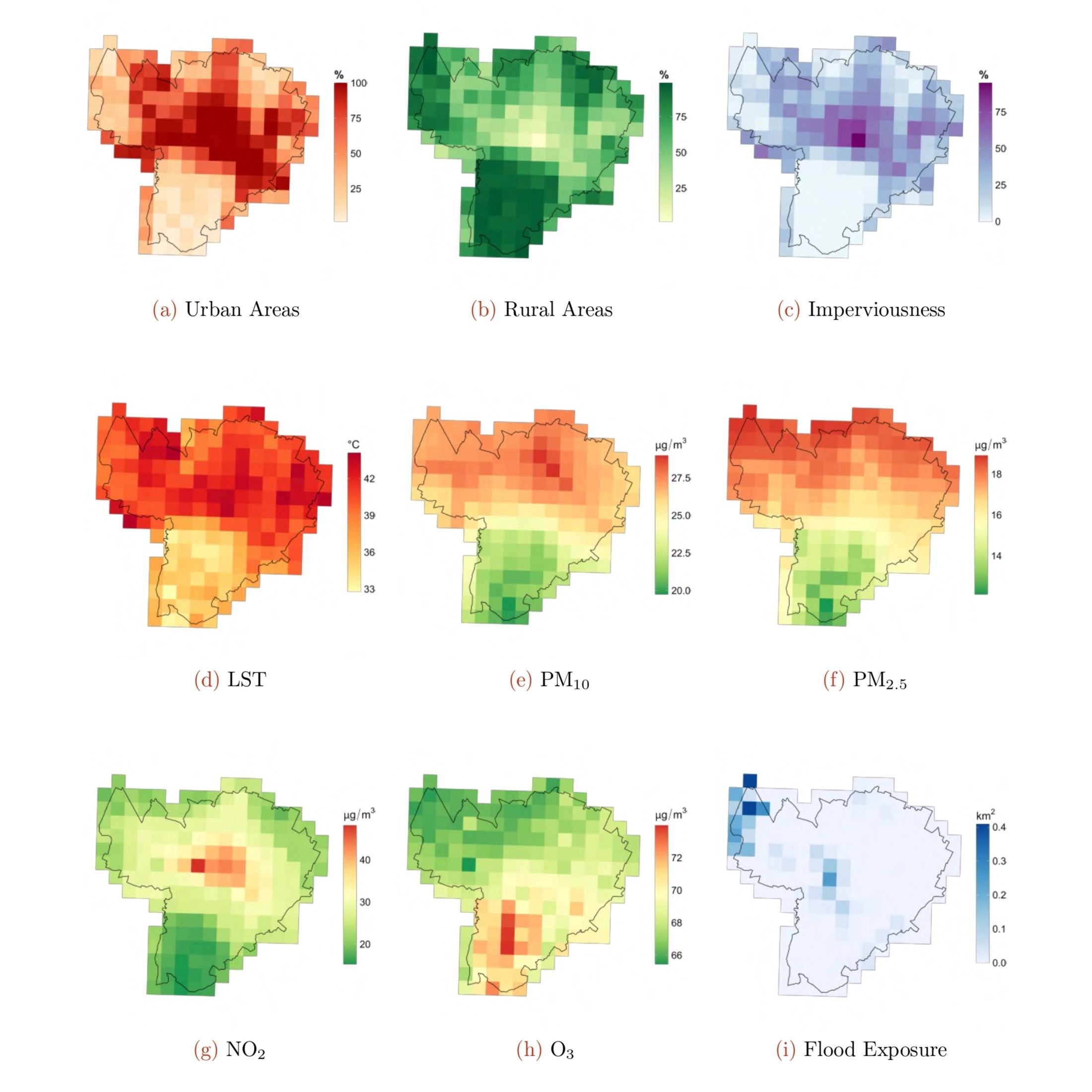}
    \caption{Maps of the variables used to construct the \textit{Environmental Urban Vulnerability Index}}
    \label{fig:envs-vars}
\end{figure}

\vspace*{3cm}
\begin{figure}[H]
    \ContinuedFloat
    \centering
    \includegraphics[width=\textwidth]{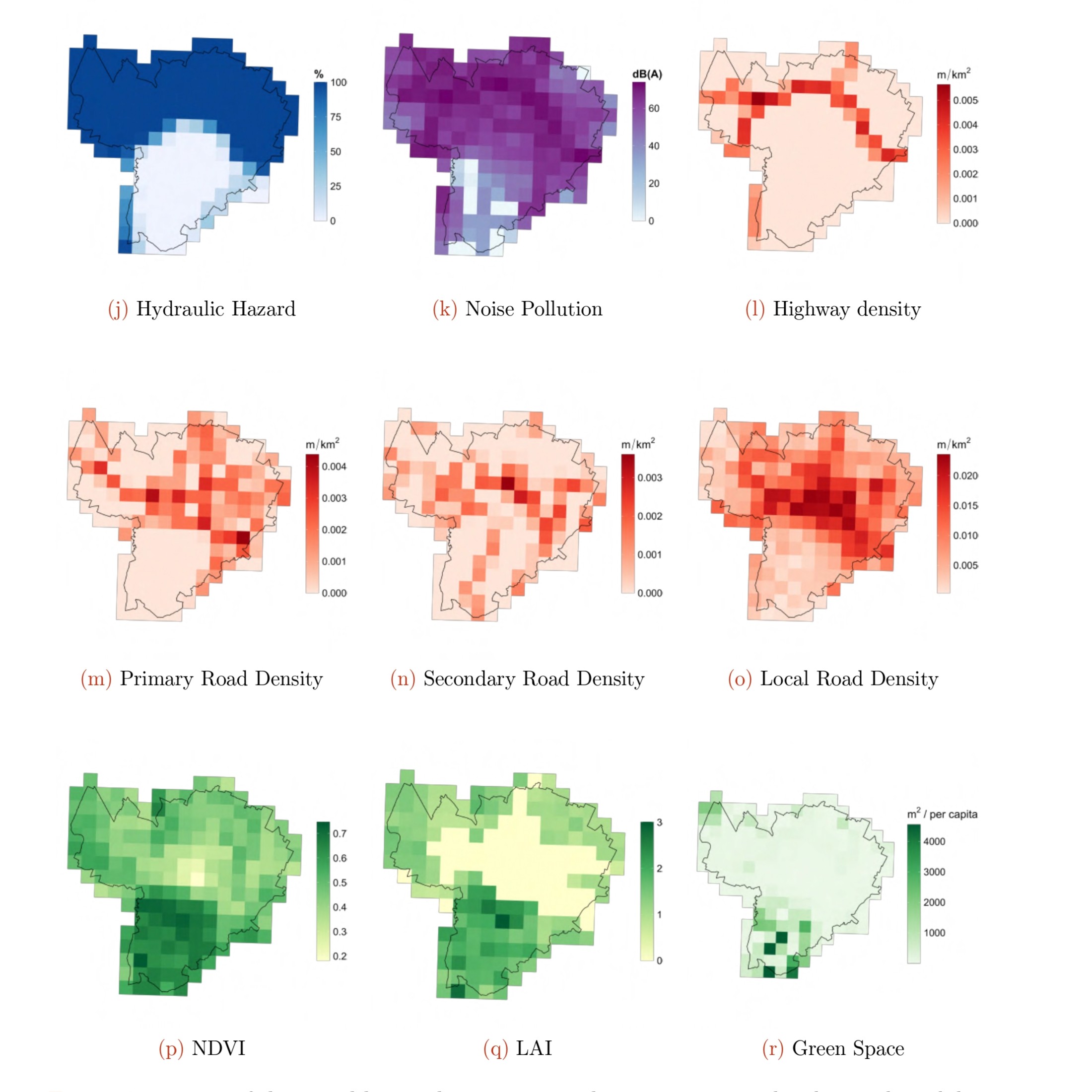}
    \caption[]{Maps of the variables used to construct the \textit{Environmental Urban Vulnerability Index}, continued}
    \label{fig:env-vars-2}
\end{figure}

\section{Methodology}\label{sec:model}

\subsection{Spatial Factor Model and Identification}
\label{subsec:spatial-factor-model}

Let $Y_{i,k}$ be the standardised value of indicator $k=1,\ldots,K$ in spatial unit $i=1,\ldots,N$. We consider a Bayesian one-factor model in which the indicators share a spatial latent factor $\eta_i$, but their relationships with that factor may vary across the study area:

\begin{equation}\label{eq:model}
Y_{i,k}=\alpha_k+\Lambda_{i,k}\eta_i+\varepsilon_{i,k},
\qquad
\varepsilon_{i,k}\overset{\mathrm{iid}}{\sim}
\mathcal{N}(0,\sigma_\varepsilon^2).
\end{equation}

Here $\alpha_k$ is an indicator-specific intercept, $\Lambda_{i,k}$ is the local factor loading, and $\sigma_\varepsilon^2$ is a common residual variance. The observations are conditionally independent given the model parameters and latent quantities.

Following Murphy et al. \cite{Murphy2026TheSyndemic}, we fix the loading of a reference indicator (\textit{Urban Areas} in the case study) to 1 across all spatial units. The remaining loadings are decomposed into a spatially constant component, $1+\beta_k$, and a spatially structured deviation, $\delta_{i,k}$:

\begin{equation}\label{eq:lambdas-dec}
\Lambda_{i,1}=1,\qquad
\Lambda_{i,k}=1+\beta_k+\delta_{i,k},
\quad k=2,\ldots,K.
\end{equation}
The component $1+\beta_k$ represents the area-wide loading of indicator $k$, while $\Lambda_{i,k}$ denotes its local loading at spatial unit $i$ and $\delta_{i,k}$ captures its deviation from the area-wide value.

The anchoring constraint is required to identify the scale and orientation of the latent factor. Without this restriction, replacing $\eta_i$ by $c_i\eta_i$ and $\Lambda_{i,k}$ by $\Lambda_{i,k}/c_i$, for any non-zero $c_i$, would leave the likelihood unchanged. Fixing $\Lambda_{i,1}=1$ rules out these location-specific rescalings and places the latent factor on the scale of the reference indicator \cite{Anderson1956StatisticalAnalysis,Lopes2004BayesianAnalysis,Murphy2026TheSyndemic}.

\subsection{Prior Specification}\label{subsec:prior-specification}

Spatial dependence in the latent factor and the loading deviations is modelled using intrinsic conditional autoregressive (ICAR) priors \cite{Besag1974SpatialSystems}. Let $\mathbf W=(w_{ij})$ be the binary adjacency matrix, with $w_{ij}=1$ when units $i$ and $j$ share a boundary and $w_{ij}=0$ otherwise, and $w_{ii}=0$. Writing $n_i=\sum_j w_{ij}$ and $\mathbf D=\operatorname{diag}(n_1,\ldots,n_N)$, the ICAR distribution for a spatial field $\boldsymbol\phi=(\phi_1,\ldots,\phi_N)^\top$ has full conditionals
\begin{equation}\label{eq:icar}
\phi_i\mid\boldsymbol\phi_{-i},\tau_\phi
\sim \mathcal N\left(
\frac{1}{n_i}\sum_{j:w_{ij}=1}\phi_j,
\frac{1}{\tau_\phi n_i}
\right),\qquad n_i>0.
\end{equation}
The corresponding joint density has kernel
\begin{equation}\label{eq:joint}
\pi(\boldsymbol\phi\mid\tau_\phi)
\propto \exp\left\{-\frac{\tau_\phi}{2}
\boldsymbol\phi^\top(\mathbf D-\mathbf W)\boldsymbol\phi\right\}.
\end{equation}
Thus, differences between neighbouring values are penalised, with the precision $\tau_\phi$ governing the strength of spatial smoothing. We assign independent ICAR priors to the factor and to each non-anchor loading-deviation field:
\begin{align}\label{eq:icar-priors}
\boldsymbol\eta&\sim\operatorname{ICAR}(\tau_\eta),\\
\boldsymbol\delta_k&\sim\operatorname{ICAR}(\tau_{\delta_k}),
\quad k=2,\ldots,K.
\end{align}

The matrix $\mathbf D-\mathbf W$ is singular, so the spatial fields are constrained by
\begin{align}\label{eq:sum-to-zero}
&\sum_{i=1}^N\eta_i=0,\\
&\sum_{i=1}^N\delta_{i,k}=0,
\quad k=2,\ldots,K.
\end{align}
For a connected graph, these restrictions remove the unspecified constant component of each field \cite{Besag1995OnAutoregressions}. They also separate the area-wide loading $1+\beta_k$ from its spatial departures $\boldsymbol{\delta}_k=(\delta_{1,k}, \dots , \delta_{N,k})^\top$. Following S\o rbye and Rue \cite{Srbye2014ScalingModelling}, we scale the ICAR structure matrices so that the precision parameters correspond to comparable generalised marginal variances.

The indicator-specific intercepts and the global loading deviations have independent Gaussian priors,
\begin{align}
\alpha_k&\sim\mathcal N(0,\tau_\alpha^{-1}),\quad k=1,\ldots,K, \label{eq:priors-alpha-beta}
\\
\beta_k&\sim\mathcal N(0,\tau_\beta^{-1}),\quad k=2,\ldots,K, \label{eq:priors-alpha-beta2}
\end{align}
with $\tau_\beta=0.25$ fixed. Penalised complexity (PC) priors \cite{Simpson2017PenalisingPriors} are assigned to the standard deviations $\sigma=\tau^{-1/2}$ associated with the spatial fields and indicator-specific intercepts, as well as to the residual standard deviation $\sigma_\varepsilon$. These priors provide a principled way to regularise model complexity by favouring a simpler base model, corresponding to zero variance, while allowing departures when supported by the data. For Gaussian random effects, the PC prior places an exponential distribution on the standard deviation, with greater prior density near zero. Its rate parameter is determined by specifying a threshold $U>0$ and a tail probability $a$ such that $\mathbb{P}(\sigma>U)=a$. Thus, choosing $a=0.05$ assigns 95\% prior probability to standard deviations below $U$, without imposing a strict upper bound. Smaller values of $U$, for a fixed $a$, imply stronger shrinkage towards zero, whereas larger values allow greater variability. For the scaled ICAR fields, this formulation provides regularisation on a comparable marginal-variance scale. In particular, the PC priors on the loading deviations favour the spatially constant loading specification, recovered when their standard deviations approach zero, while allowing local heterogeneity when supported by the observations. For the empirical analysis, we use
\begin{align}
\mathbb{P}&(\sigma_\alpha>0.5)=0.05, \label{eq:pc-priors-alpha} \\
\mathbb{P}&(\sigma_\eta>1)=0.05, \label{eq:pc-priors-beta} \\
\mathbb{P}&(\sigma_{\delta_k}>1)=0.05\ (k=2,\ldots,K), \label{eq:pc-priors-delta} \\
\mathbb{P}&(\sigma_\varepsilon>1)=0.05. \label{eq:pc-priors-epsilon}
\end{align}

\subsection{Model Implementation}
\label{subsec:model-implementation}

The model was fitted in R using the \texttt{inlabru} package \cite{Rue2009ApproximateApproximations,Bachl2019Inlabru:Data}, which extends the integrated nested Laplace approximation (INLA) framework to models with non-linear predictors. In particular, \texttt{inlabru} allows us to accommodate the non-linear product of the loadings and the latent factor by iteratively linearising the predictor around an updated linearisation point and refitting the resulting model using INLA until convergence. 

Spatial neighbourhoods used in the ICAR priors were constructed from the grid polygons using rook contiguity, so that cells are adjacent only when they share a boundary segment. 

The loading of \emph{Urban Areas}, the reference indicator, was fixed to 1 directly in the predictor. The remaining loadings were assembled from their global and spatial components according to Equation~\ref{eq:lambdas-dec}, using the priors described in Section~\ref{subsec:prior-specification}. A step-by-step tutorial illustrating the implementation of the proposed model using the \texttt{inlabru} package is provided in Appendix~\ref{app:tutorial}.

Posterior means and 95\% credible intervals were obtained for the latent factor and model parameters. We also generated $B=1000$ joint draws from the fitted posterior approximation to summarise derived quantities, including the local loading magnitudes and the ranks of the spatial units. For comparison, the spatially constant loading model was fitted with $\delta_{i,k}=0$ for all $i$ and $k\geq2$, leaving the other model components and prior specifications unchanged. Model fit was assessed using the deviance information criterion (DIC), the widely applicable information criterion (WAIC), and conditional predictive ordinates (CPOs).

\subsection{Normalised Absolute Loadings}
\label{subsec:normalised-loadings}

The spatially varying loadings describe the direction and magnitude of the association between each indicator and the latent factor. Following the idea introduced by Murphy et al \cite{Murphy2026TheSyndemic}, to compare their relative magnitudes within a spatial unit, we define the normalised absolute loading for indicator $k$ in unit $i$ as
\begin{equation}\label{eq:loadings-scaled}
\Lambda_{i,k}^{*(b)}=
\frac{|\Lambda_{i,k}^{(b)}|}{\sum_{j=1}^{K}|\Lambda_{i,j}^{(b)}|},
\qquad k=1,\ldots,K,
\end{equation}
where $b=1,\ldots,B$ indexes joint posterior draws of the loadings. The calculation includes the anchor loading, $\Lambda_{i,1}^{(b)}=1$. For each draw and spatial unit, the resulting values lie between 0 and 1 and sum to 1 across indicators. They therefore describe the relative strength of the local measurement coefficients, irrespective of sign. The benchmark $1/K$ corresponds to equal absolute loading magnitudes; values above it indicate an association that is relatively stronger than this benchmark at the location considered.

\subsection{Posterior Rank-based Exceedance Regions}
\label{subsec:exceedance-regions}

To assess uncertainty in the spatial ordering of the latent factor, we rank the $N$ units separately within each joint posterior draw of $\boldsymbol\eta$. Let $R_i^{(b)}=\operatorname{rank}(\eta_i^{(b)})$, with rank 1 assigned to the lowest factor value and rank $N$ to the highest. The draws of $R_i$ provide posterior rank summaries, including credible intervals, without treating the ordering induced by posterior means as certain.

We focus on membership in the $C$ highest- and lowest-ranked units. The corresponding posterior probabilities are estimated by

\begin{align}
p_i^{+}&=\mathbb{P}(R_i>N-C\mid\mathbf Y)
\approx \frac{1}{B}\sum_{b=1}^{B}
\mathbb{I}\!\left\{R_i^{(b)}>N-C\right\}, \label{eq:rank-exceedance} \\
p_i^{-}&=\mathbb{P}(R_i\leq C\mid\mathbf Y)
\approx \frac{1}{B}\sum_{b=1}^{B}
\mathbb{I}\!\left\{R_i^{(b)}\leq C\right\},
\end{align}

where $\mathbb{I}\{\cdot\}$ is the indicator function. For the case study, we use $C=20$ out of $N=185$ spatial units, corresponding to approximately 10.8\% of the units in each tail, and $B=1000$ posterior draws.

To obtain a spatial classification, we define the upper and lower exceedance regions as 
\begin{equation}
    \mathcal E^{+}=\{i:p_i^{+}>0.5\}
\end{equation} and 
\begin{equation}
    \mathcal E^{-}=\{i:p_i^{-}>0.5\}.
\end{equation} These regions contain the units that are more likely than not to belong to the corresponding extreme group. Their sizes need not equal $C$, and they are based on marginal membership probabilities rather than a joint posterior coverage requirement. 

\section{Results}\label{sec:application}

\subsection{Environmental Vulnerability and Spatially Varying Loadings}

Convergence was achieved after 43 iterations, when the maximum change in the linearisation point, standardised by the corresponding posterior standard deviation, reached $0.098$, falling below the default tolerance of $0.1$ implemented in \texttt{inlabru} \cite{inlabruOptions}.

\begin{figure}[ht!]
    \centering
    \subfloat[Mean]{\includegraphics[width=0.48\textwidth]{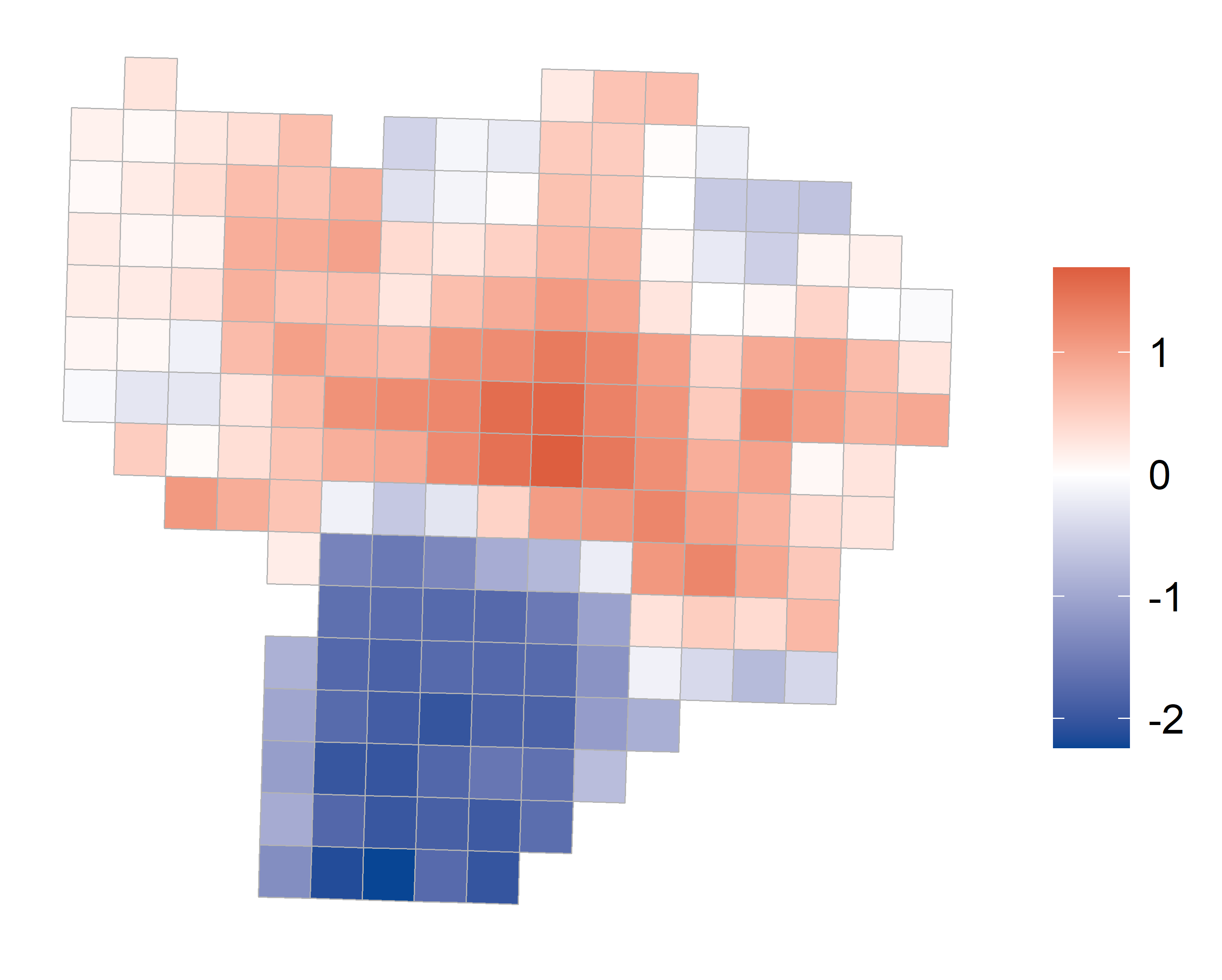}
        \label{fig:eta-spatial-mean}}
    \hfill
    \subfloat[SD]{
\includegraphics[width=0.48\textwidth]{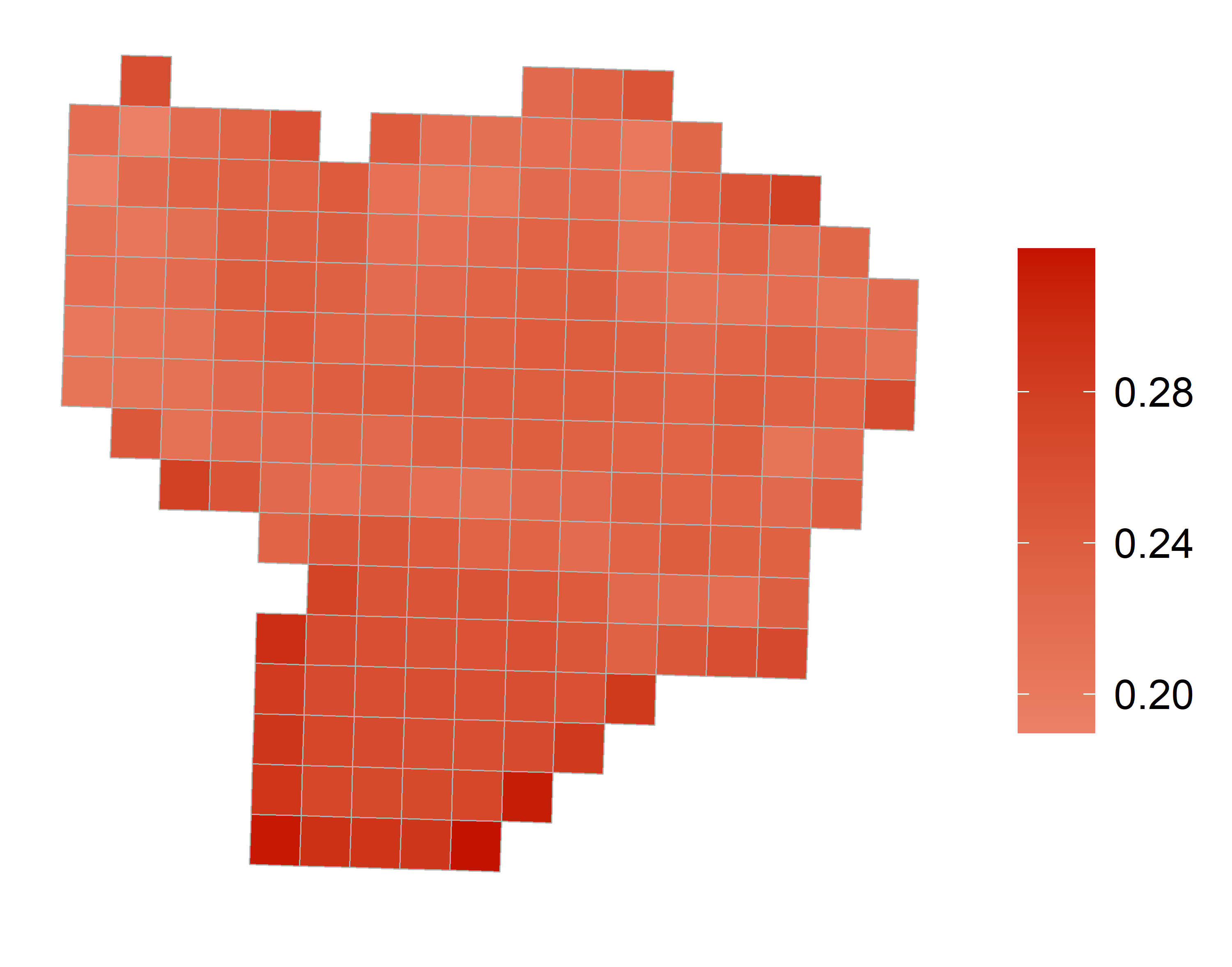}
        \label{fig:eta-spatial-sd}}
        \vspace{0.4cm}
    \caption{Posterior (a) mean and (b) standard deviation (SD) of the latent factor $\boldsymbol{\eta}$ for the model with spatial loadings}
    \label{fig:eta-spatial}
\end{figure}

Figure~\ref{fig:eta-spatial-mean} shows the posterior mean and standard deviation of the latent factor for the spatially varying-loading model. Higher posterior means form a relatively continuous area across the central and western parts of Bologna, while lower values are found mainly in the south and north-east. Posterior standard deviations are fairly similar across cells (Figure~\ref{fig:eta-spatial-sd}), although uncertainty is somewhat greater in a few locations with fewer neighbours in the adopted adjacency graph.

\begin{figure}[H]
    \centering
    \includegraphics[width=\linewidth]{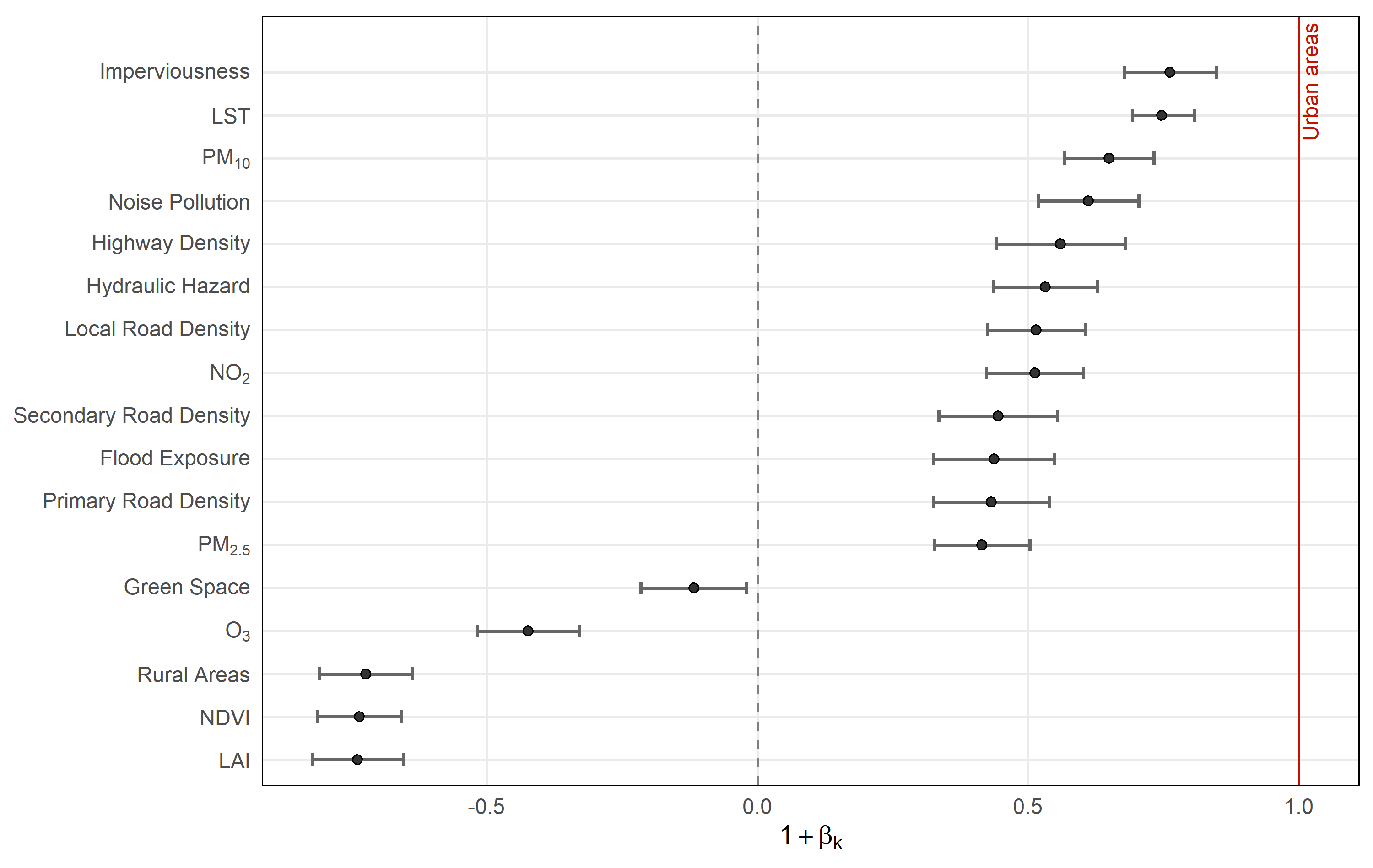}
    \caption{Posterior means and 95\% credible intervals for the variable-specific global loadings $1+\beta_k$ in the model with spatially varying loadings}
    \label{fig:vuln-betas}
\end{figure}

The area-wide loadings, $1+\beta_k$, vary considerably between indicators (Figure~\ref{fig:vuln-betas}). Most are positive, whereas \emph{Rural Areas}, \emph{O$_3$}, \emph{NDVI}, \emph{LAI} and \emph{Green Space} have negative posterior means. The direction of these associations is consistent with the interpretation of the factor relative to the \emph{Urban Areas} anchor. The loadings are not, however, constant across the study region. As shown by the estimated local loading surfaces (Figure~\ref{fig:loadings}), LST has an almost uniformly positive relationship with the factor, and NDVI and LAI remain predominantly negative with limited spatial variation. Other indicators exhibit more pronounced local differences. In particular, the posterior mean loadings for \emph{PM$_{2.5}$}, \emph{O$_3$}, \emph{Flood Exposure}, \emph{Secondary Road Density} and \emph{Green Space} vary appreciably in magnitude and sometimes in sign. The associations for \emph{Hydraulic Hazard} and \emph{Highway Density} are more spatially concentrated, reflecting the localised occurrence of mapped hazard areas and major transport corridors. These patterns indicate that a single loading per indicator would conceal some of the spatial variation in the fitted measurement relationships. A change in the sign of a posterior mean loading should not, on its own, be interpreted as conclusive evidence of a sign reversal without considering the corresponding posterior uncertainty.

\subsection{Relative Magnitude of Local Loadings}
\label{subsec:results-normalised-loadings}

Figure~\ref{fig:normalised-loading-contributions} displays the posterior means of the normalised absolute loadings defined in Section~\ref{subsec:normalised-loadings}. The reference value $1/K=1/18\approx0.056$ corresponds to equal absolute loading magnitudes within a cell. The maps reveal distinct spatial patterns that are less apparent when comparing the unnormalised loading surfaces alone.

\begin{figure}[H]
    \centering
\includegraphics[width=\linewidth]{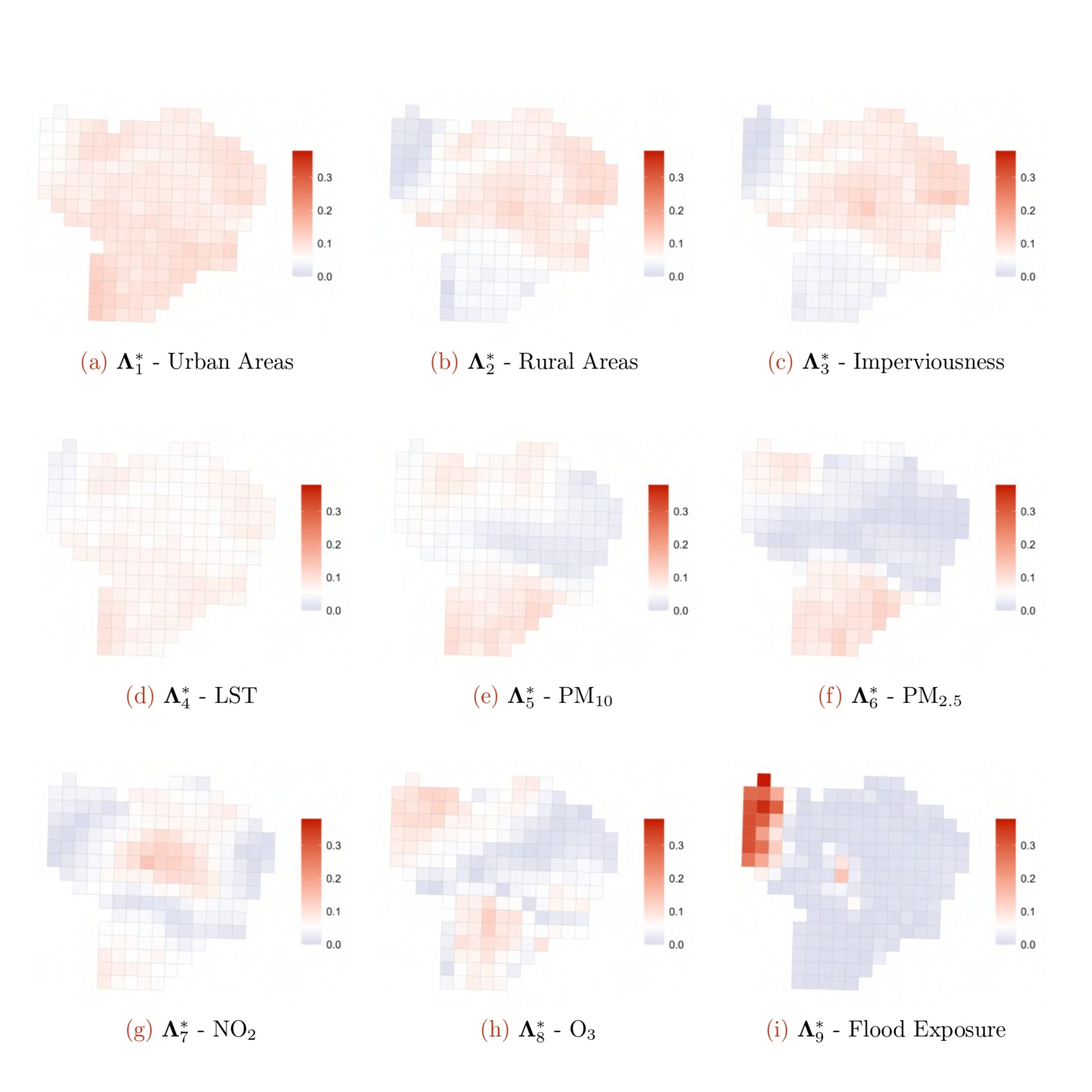}
    \caption{Normalised absolute loading magnitudes $\boldsymbol\Lambda^{*}_{k}$. The colour scale is centred at the equal-contribution benchmark $1/K$ (here, $1/18\approx 0.06$), so that white indicates that variable $k$ contributes the same share as each variable would under equal weighting}
    \label{fig:normalised-loading-contributions}
\end{figure}

\begin{figure}[H]
    \ContinuedFloat
    \centering
\includegraphics[width=\linewidth]{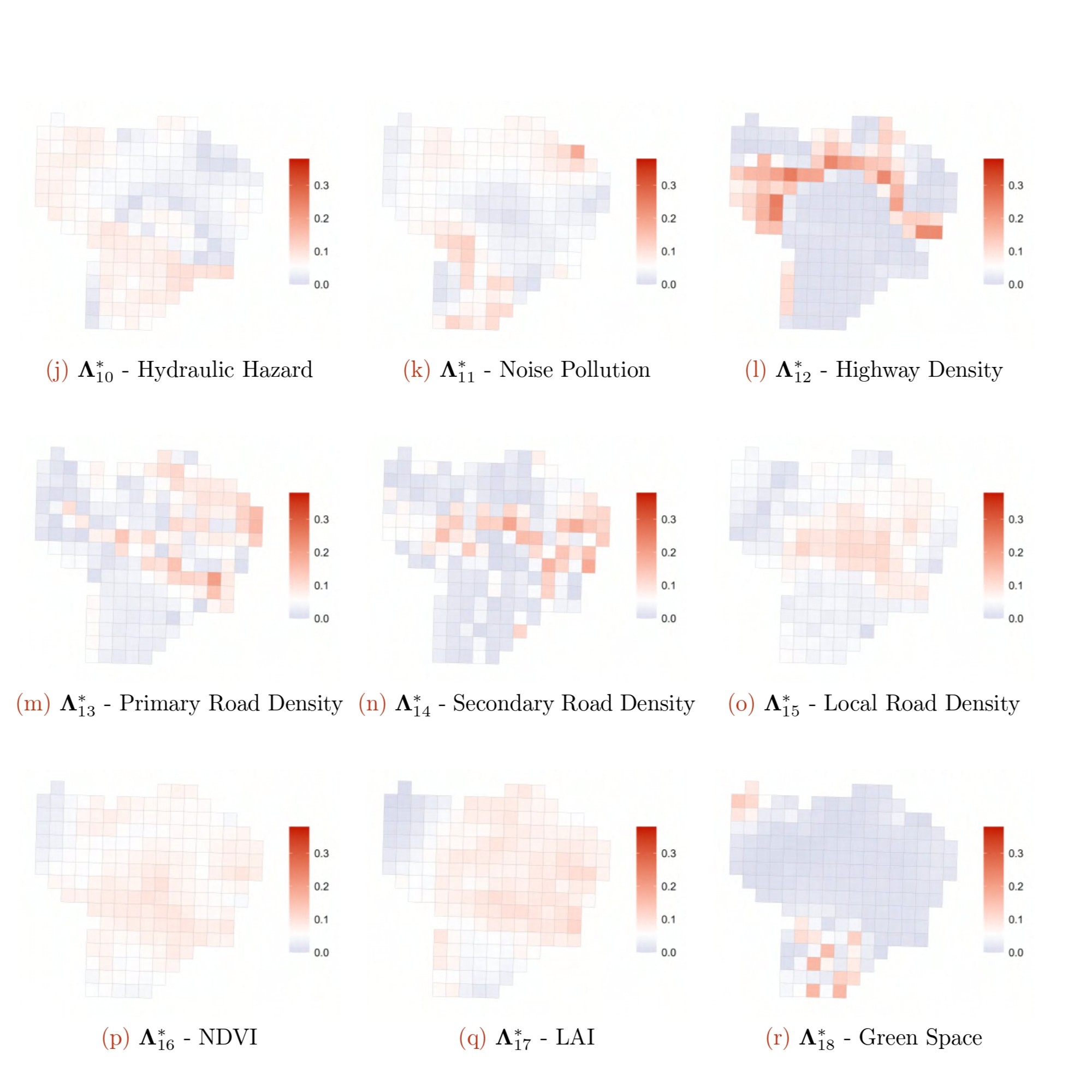}
    \caption[]{Normalised absolute loading magnitudes $\boldsymbol\Lambda^{*}_{k}$. The colour scale is centred at the equal-contribution benchmark $1/K$ (here, $1/18\approx 0.06$), so that white indicates that variable $k$ contributes the same share as each variable would under equal weighting, continued}
    \label{fig:normalised-loading-contributions-2}
\end{figure}

\emph{Rural Areas}, \emph{Imperviousness} and \emph{NO$_2$} have relatively large normalised loadings in the northern part of the municipality, while \emph{Local Road Density} is more prominent in the central-northern cells. By contrast, the relative magnitudes of \emph{PM$_{10}$}, \emph{PM$_{2.5}$} and \emph{O$_3$} tend to be higher in the south. NDVI and LAI show similar southern concentrations. These differences indicate that the strength of the indicators' relationships with the common factor is not distributed uniformly across the municipality of Bologna.

Some patterns are more localised. \emph{Flood Exposure} has small relative loading magnitudes in most cells, but considerably larger values in a narrow north-western area. \emph{Highway Density} follows the main northern and western transport corridors, whereas the other road-density indicators show more diffuse variation. \emph{Green Space} is comparatively weak over most of the municipality, with a concentration of larger values in the south-west. The normalised magnitudes for \emph{Urban Areas}, \emph{LST} and \emph{Hydraulic Hazard} remain close to the equal-magnitude reference across much of the study area.

Since the normalisation uses absolute values, these maps do not distinguish positive from negative loadings. They should therefore be read alongside the signed loading surfaces: a large normalised loading indicates a comparatively strong local measurement relationship, not a positive contribution to vulnerability or a proportion of variance explained.

\subsection{Uncertainty in Spatial Rankings}

The posterior distribution also provides information about the stability of the spatial ordering implied by the estimated factor. For each of 1,000 joint posterior draws, the 185 cells were ranked from least to most vulnerable. The median width of the cell-specific 95\% posterior rank intervals was 55 positions, about 30\% of the total ranking scale (Figure \ref{fig:rank-caterpillar}). Thus, the main spatial contrasts are clearer than the exact ordering of individual cells.

\begin{figure}[ht!]
    \centering
    \setcounter{subfigure}{0}
    \subfloat[]{
    \includegraphics[width=0.48\linewidth]{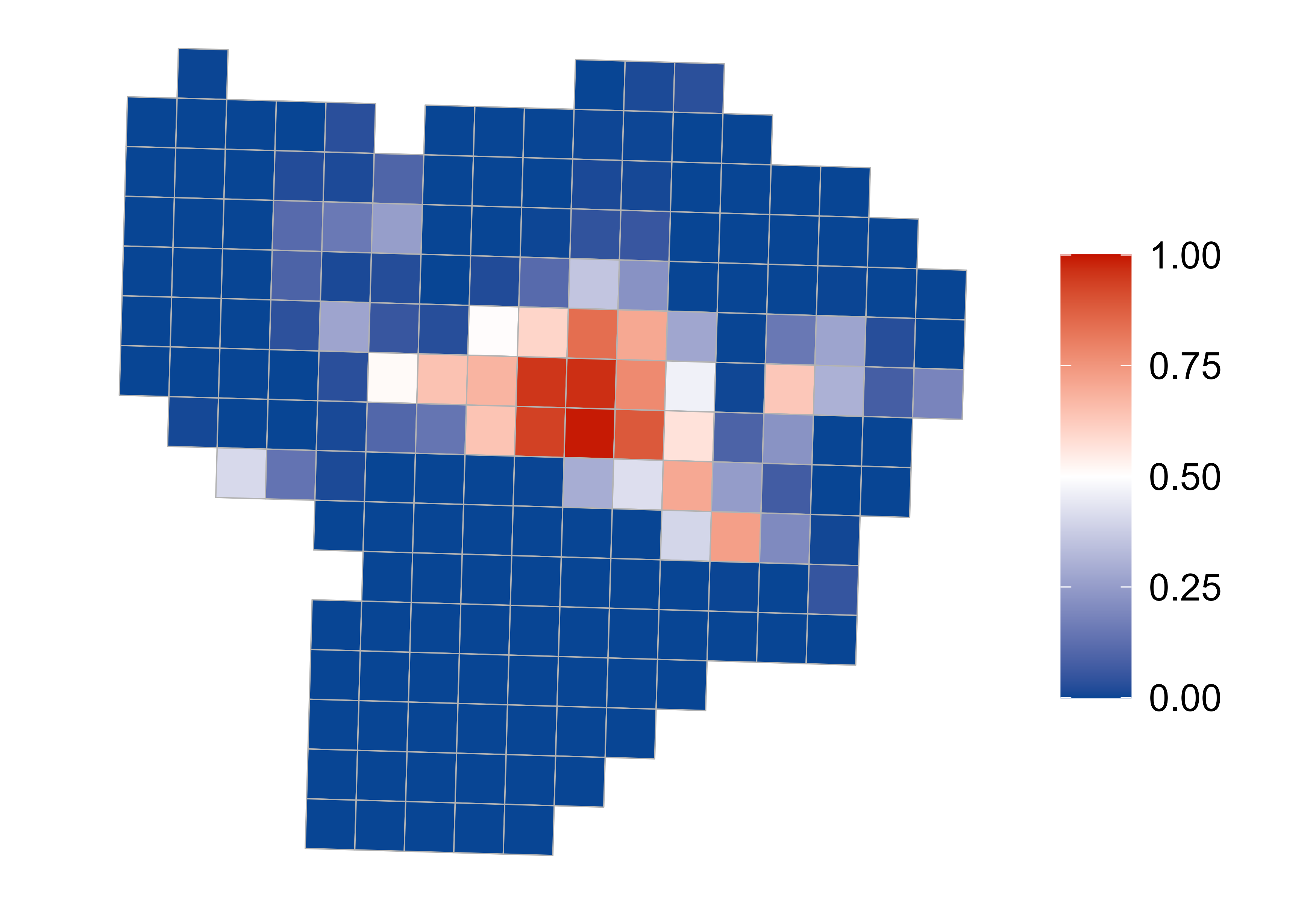}
    \label{fig:exceedance-map}}
    \hfill
    \subfloat[]{
    \includegraphics[width=0.48\linewidth]{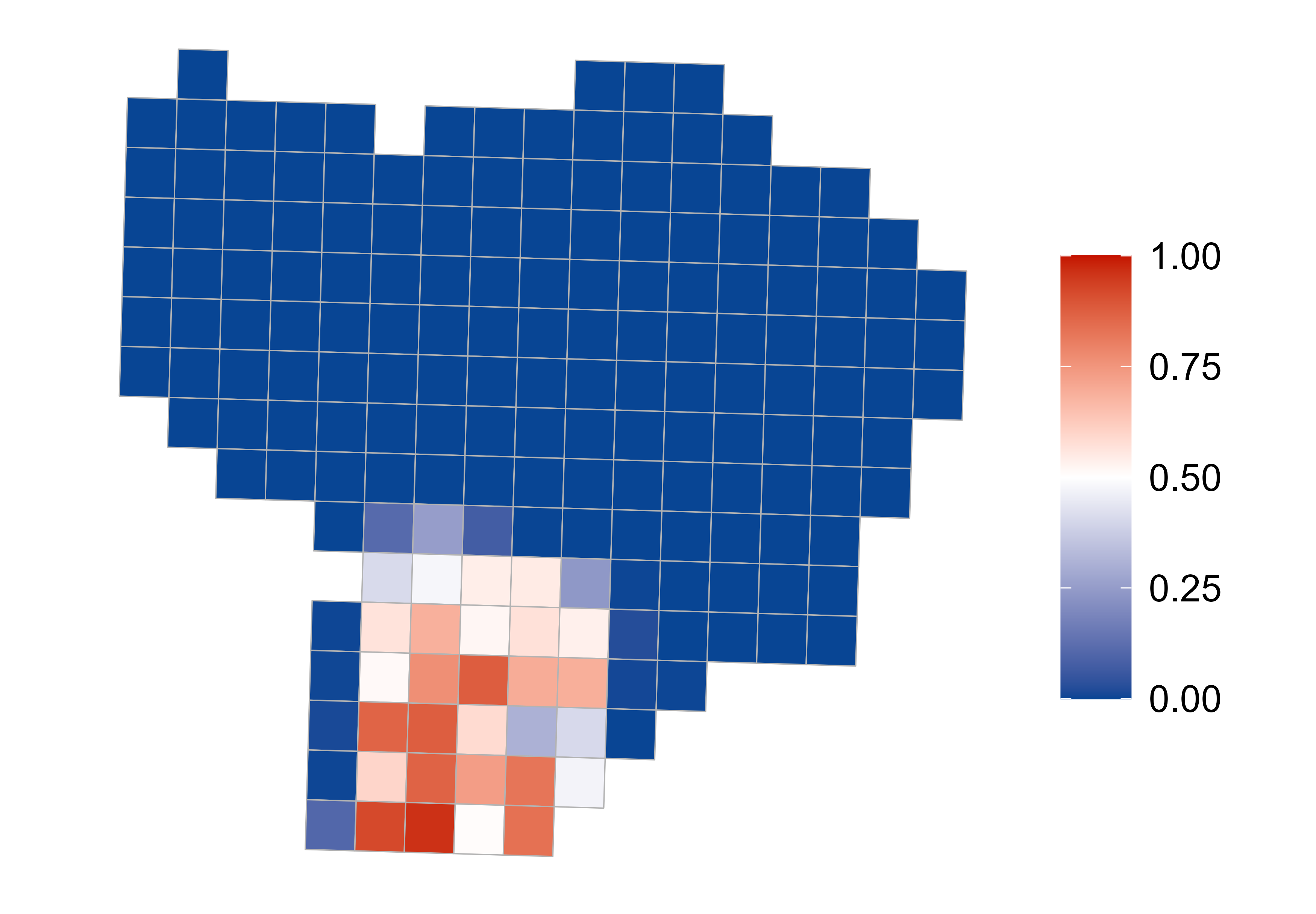}
    \label{fig:exceedance-map-lower}}
    \caption{Posterior probability that each grid cell belongs to (a) the 20 most vulnerable cells and (b) the 20 least vulnerable cells}
    \label{fig:exceedance-maps}
\end{figure}

Figure~\ref{fig:exceedance-maps} presents the posterior probabilities that a cell belongs to the 20 highest- or 20 lowest-ranked cells, corresponding to approximately 11\% of the study area in each tail. High probabilities of membership in the upper group occur mainly in the central urban area, while the lower group is concentrated in the south and south-west. Probabilities become less decisive around the boundaries of these areas. Ranking uncertainty is therefore relevant when identifying individual priority cells, even where the posterior-mean map suggests a coherent spatial pattern. A map with the spatial extent of cells with posterior probability greater than 0.5 of belonging
to the 20 most vulnerable cells or to the 20 least vulnerable cells is shown in Figure \ref{fig:vulnerability-areas}.

\subsection{Comparison with Spatially Constant Loadings}

\begin{figure}[ht!]
    \centering
    \subfloat[Mean]{\includegraphics[width=0.48\textwidth]{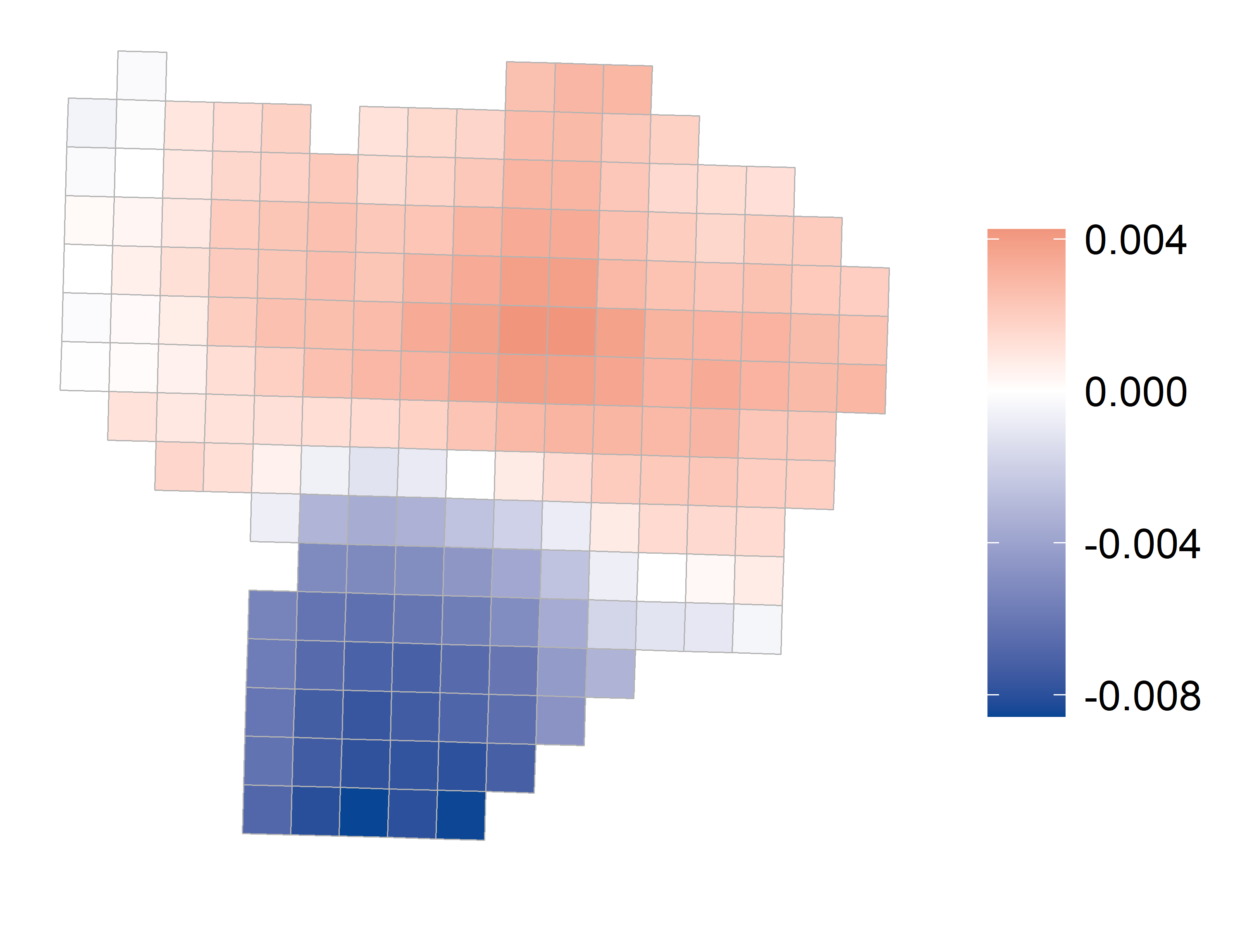}
        \label{fig:eta_fixed-mean}}
    \hfill
    \subfloat[SD]{
\includegraphics[width=0.48\textwidth]{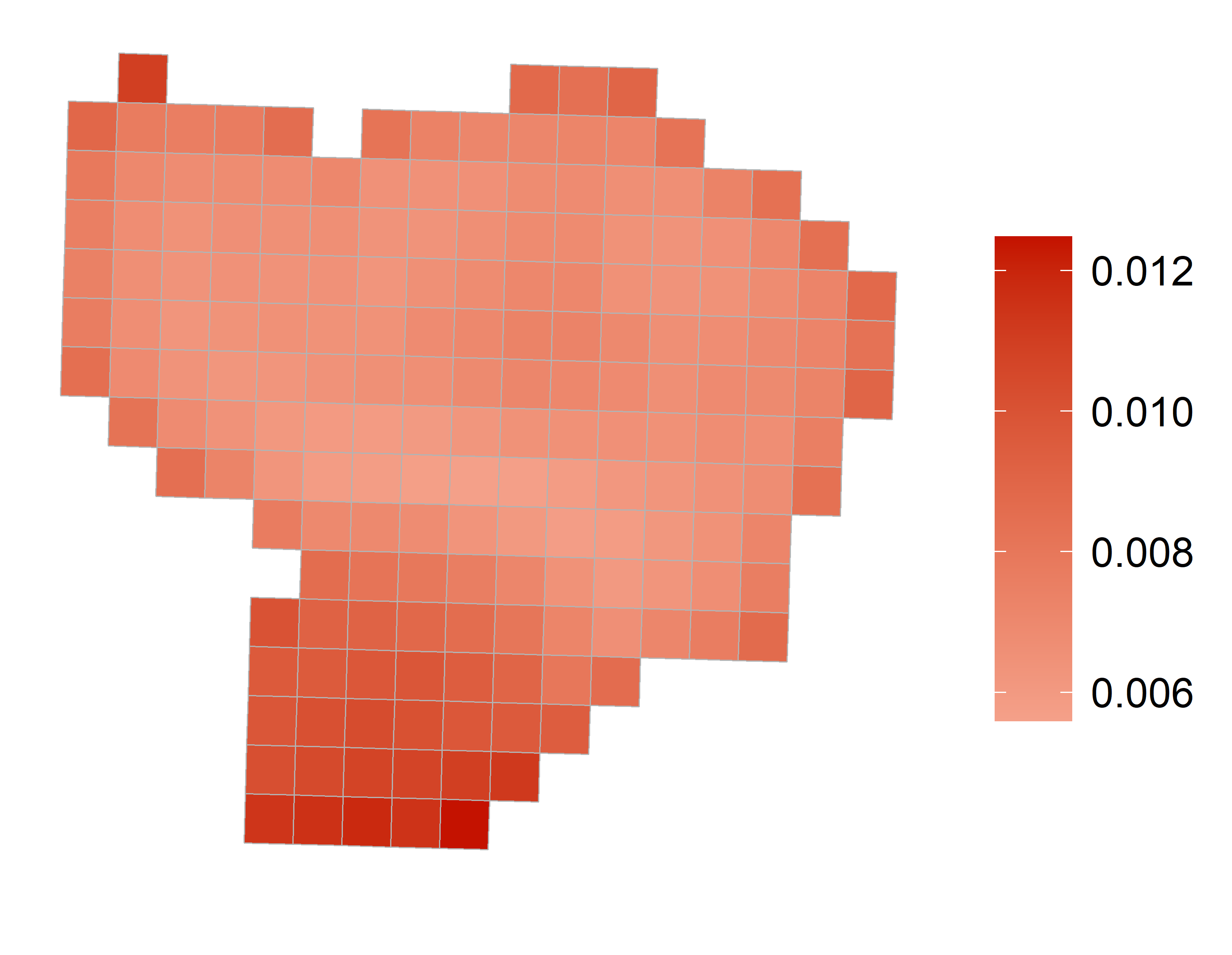}
        \label{fig:eta_fixed-sd}}
        \vspace{0.4cm}
    \caption[(a) Posterior mean and (b) standard deviation of $\boldsymbol{\eta}$ for the model with fixed loadings.]{(a) Posterior mean and (b) standard deviation (SD) of $\boldsymbol{\eta}$ for the model with fixed loadings}
    \label{fig:eta-fixed-all}
\end{figure}

The spatially varying-loading model was compared with the nested specification in which $\delta_{i,k}=0$ for every cell and non-anchor indicator. Both models use the same anchor, latent spatial prior and priors for the remaining common parameters. The posterior mean factor under the constant-loading model is smoother and has a much smaller numerical range (Figure~\ref{fig:eta-fixed-all}). This scale difference is also evident in the posterior mean of the latent-field standard deviation, which is approximately 0.01 under fixed loadings and 0.65 under spatially varying loadings (Table~\ref{tab:full-vs-fixed-fit}). 

The fixed-loading estimates generally preserve the direction of the area-wide indicator associations (Figure \ref{fig:vuln-betas-fixed}). \emph{Flood Exposure} is the only indicator whose 95\% credible interval for the constant loading includes zero. The credible intervals for the global loading components are narrower in the spatially varying model, although these estimates refer to the area-wide part of a measurement relationship that can also vary locally.

The models differ markedly in fit and effective complexity (Table~\ref{tab:full-vs-fixed-fit}). DIC decreases from 7434.69 under fixed loadings to 5860.18 under spatially varying loadings, and WAIC from 7430.24 to 5652.76. The corresponding effective numbers of parameters are substantially larger in the latter model, as expected from the indicator-specific spatial fields. Both DIC and WAIC therefore favour the more flexible specification despite their complexity penalties. The estimated marginal log-likelihood instead favours fixed loadings ($-3957.34$ versus $-4870.56$). Since marginal likelihoods integrate over the prior distribution and can be sensitive to prior specification, the disagreement should not be reduced to a single claim of model superiority. The comparison provides evidence of improved in-sample fit according to DIC and WAIC, alongside greater complexity and a less favourable marginal likelihood.

\begin{table}[htbp]
\centering
\caption{Comparison of the spatially constant- and spatially varying-loading models. Posterior standard deviations are reported as posterior mean (standard deviation)}
\label{tab:full-vs-fixed-fit}
\begin{tabular}{lrr}
\toprule
 & \textbf{Constant loadings} & \textbf{Spatially varying loadings} \\
\midrule
DIC & 7434.69 & 5860.18 \\
Effective parameters (DIC) & 23.08 & 1279.15 \\
WAIC & 7430.24 & 5652.76 \\
Effective parameters (WAIC) & 23.59 & 839.52 \\
Marginal log-likelihood & $-3957.34$ & $-4870.56$ \\
$\sigma_\varepsilon$ & 0.73 (0.01) & 0.48 (0.01) \\
$\sigma_\eta$ & 0.01 (0.004) & 0.65 (0.05) \\
$\sigma_\alpha$ & 0.01 (0.01) & 0.23 (0.04) \\
\bottomrule
\end{tabular}
\end{table}

\subsection{Model Checks and Sensitivity}

We conducted two sensitivity analyses to assess the dependence of the estimated latent factor and measurement relationships on the choice of anchor variable and the prior specification, respectively.

For the anchor sensitivity analysis, the model was refitted using each of the 18 indicators in turn as the reference variable, while retaining the same prior specifications. Since changing the anchor modifies both the reference scale of the latent factor and the indicator whose loading is constrained to be spatially constant, comparisons focused on the agreement between the estimated spatial patterns. The main spatial configuration of the latent factor was relatively stable across alternative anchor choices, with the largest differences observed when \emph{Flood Exposure} was used as the reference indicator. Greater sensitivity was observed in the estimated global loadings and loading-deviation surfaces, as well as in model fit.

For the prior sensitivity analysis, we considered more concentrated and more diffuse prior distributions for each of the five model components, changing one prior at a time while retaining the remaining baseline specifications.
Most alternative prior specifications produced latent surfaces similar to those obtained under the baseline. The main exceptions concerned stronger shrinkage of the global and spatial loading deviations. While stronger shrinkage of the former primarily affected the magnitude of the estimated factor, stronger shrinkage of the latter also affected its spatial configuration and led to a deterioration in model fit. Detailed results of the anchor and prior sensitivity analyses are reported in Appendices~\ref{sec::anchor-sensitivity-results} and~\ref{sec::prior-sensitivity-result}.

\begin{figure}[h]
    \centering
    \includegraphics[width=\linewidth]{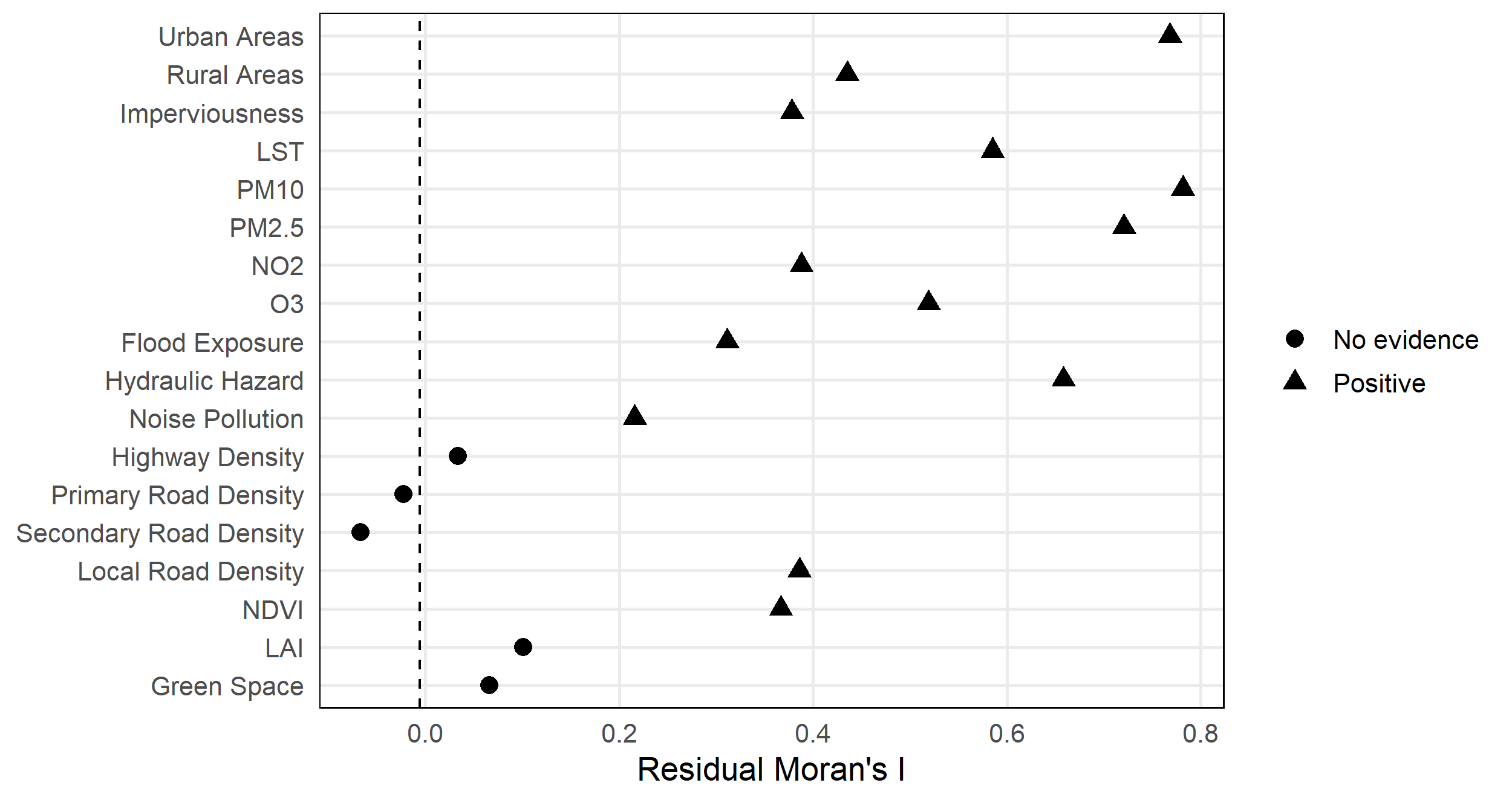}
    \caption{Residual spatial autocorrelation by variable, measured by Moran's I on the posterior-mean residuals $\hat\varepsilon_{i,k}$}
    \label{fig:residual-moran}
\end{figure}

While the sensitivity analyses indicate that the main spatial pattern of the latent factor is relatively robust to most of the alternative specifications considered, residual diagnostics reveal limitations of the one-factor assumption. After Benjamini--Hochberg adjustment of permutation-based tests \cite{Miller1981SimultaneousInference,Benjamini1995ControllingTesting}, 13 of the 18 indicators retained positive residual spatial autocorrelation (Figure \ref{fig:residual-moran}). Moran's $I$ exceeded 0.6 for \emph{Urban Areas}, PM$_{10}$, PM$_{2.5}$ and \emph{Hydraulic Hazard}. Residual associations also persisted between related indicators, notably the two particulate-matter variables and several land-cover measures (Figure \ref{fig:residual-cross-correlation}). Thus, although spatially varying loadings accommodate geographical differences in the measurement relationships, they do not remove all spatial and cross-indicator dependence left unexplained by the common factor.

\section{Simulation study}\label{sec:sim}

\begin{figure}[t!]
    \centering
    \includegraphics[width=\linewidth]{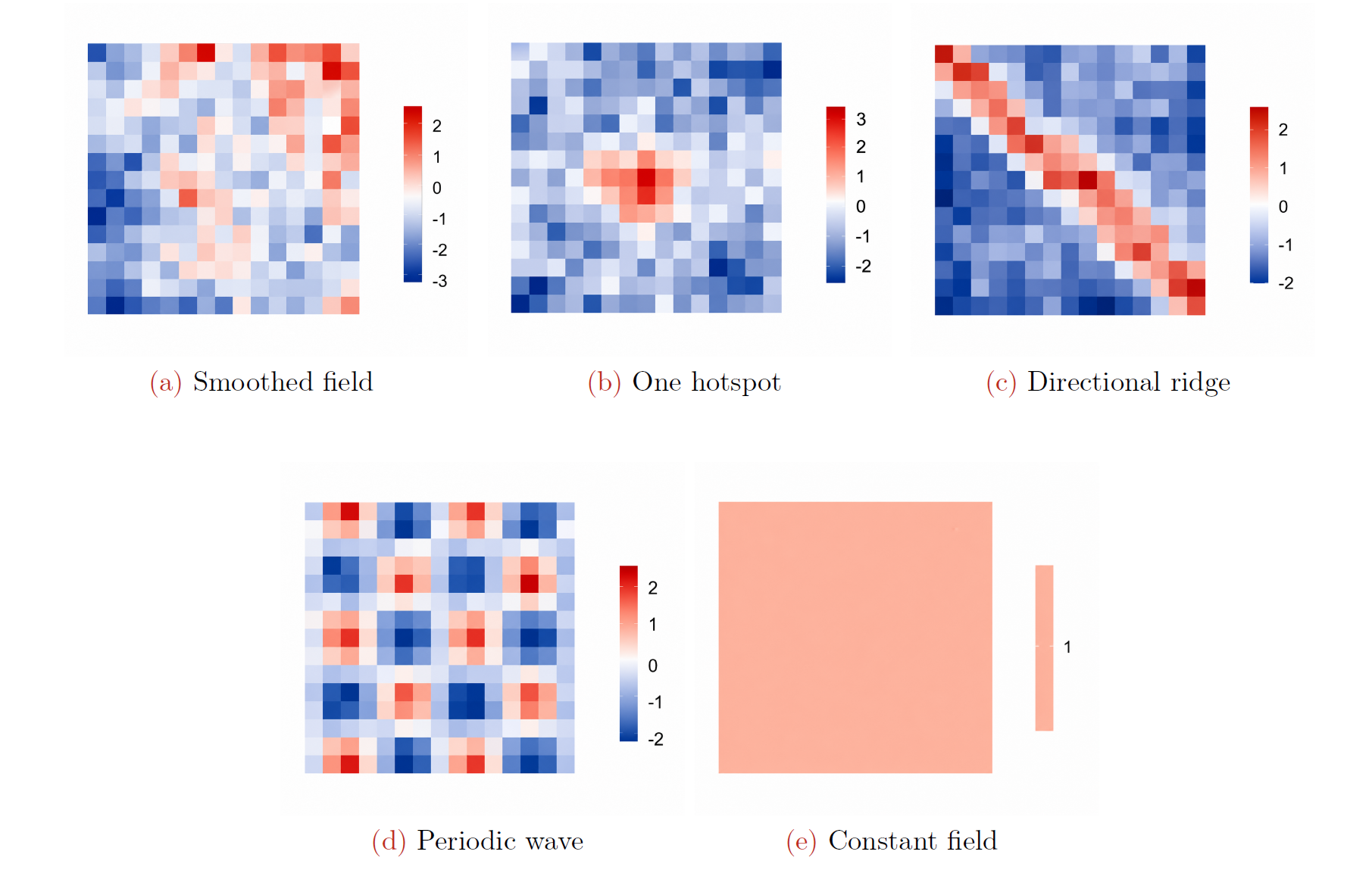}
    \caption{Latent-field configurations used in the simulation study: (a) a smoothed ICAR field, (b) one localised hotspot, (c) a directional ridge, (d) a periodic wave, and (e) a spatially constant field}
\label{fig:spat-pattern-sim}
\end{figure}

We conducted a simulation study to examine how allowing spatial variation in factor loadings affects recovery of the latent field, estimation of the measurement relationships, and model fit. The proposed model was compared with an otherwise equivalent specification in which the loadings were constrained to be spatially constant. The design includes heterogeneous measurement relationships as well as settings with little or no spatial signal.

\subsection{Simulation Design}\label{subsec:sim-design}

Data were generated on a $15\times15$ regular lattice ($N=225$) with rook-contiguity neighbourhoods and $K=9$ observed variables. The smaller number of variables compared with the Bologna application reduced computational cost while allowing different loading patterns within each simulated dataset.

Observations were generated according to Equation~\ref{eq:model}, with loading surfaces defined as
\begin{equation}\label{eq:sim-loading-dgp}
\Lambda_{i,k}=\mu_k+\sqrt{s_k}\,z_{i,k},
\end{equation}
where $\mu_k$ denotes the constant component, $s_k$ controls the magnitude of spatial variation, and $z_{i,k}$ represents a spatial pattern. Five pattern families were considered: an ICAR-smoothed surface, a localised hotspot, a directional ridge, a periodic wave, and a constant field (Figure~\ref{fig:spat-pattern-sim}). Non-constant patterns were centred and standardised to unit sample standard deviation. For spatially varying loadings, $s_k\sim\mathcal U(0.05,1)$, whereas $s_k=0$ for spatially constant loadings. The pattern family and its parameters were drawn independently for each indicator and replicate, according to the scenario considered.

For the first indicator, the constant component was generated as $\mu_1\sim\mathcal N(5,2^2)$, and the resulting loading surface was shifted upwards when necessary to ensure positivity across the lattice. For the remaining indicators ($k\geq2$), we set $\mu_k=1+\beta_k$, with $\beta_k\sim\mathcal N(0,2^2)$. Indicator intercepts were drawn from $\mathcal N(0,0.3^2)$ and the residual standard deviation from $\mathcal U(0.1,1)$.

Six data-generating scenarios were examined. In the first four, the true latent factor followed one of the non-constant spatial patterns (i.e., randomly selected among smoothed, hotspot, ridge, or wave), while each indicator's loading was generated according to either a spatially constant or a spatially varying specification i.e., randomly selected among smoothed, hotspot, ridge,  wave, or constant). The remaining two scenarios used a constant latent factor, $\eta_i=1$: one included both spatially constant and spatially varying loadings, whereas the other assigned spatially constant loadings to all indicators.

The non-constant factor surfaces were centred and standardised, and one realisation of each latent surface was held fixed within its scenario. For each scenario, we generated $1{,}000$ independent datasets, redrawing the loadings, intercepts and residual variation in each replicate. To assess model performance under more pronounced heterogeneity in the measurement structure, we also examined the subset of replicates from the first four scenarios in which all nine generated loadings varied spatially.

Each dataset was analysed with both models using \texttt{inlabru} and the prior specifications described in Section~\ref{subsec:prior-specification}. Both fitted models fixed the first loading to one, whereas its generating value could vary spatially. Factor recovery was assessed using the Pearson correlation and mean absolute error (MAE) between the standardised generating factor and the posterior mean factor, after aligning its sign and standard deviation with those of the generating surface. When the generating factor was constant, correlation was undefined, and the mean absolute deviation of the estimated factor from zero was examined instead. To compare loadings on the fitted model's reference scale, we used the generating relative loadings
\begin{equation}\label{eq:sim-relative-loading}
R_{i,k}=\frac{\Lambda_{i,k}}{\Lambda_{i,1}},
\qquad k=2,\ldots,K.
\end{equation}
For each replicate, the MAE was calculated separately for each non-reference indicator across the spatial units. The resulting distributions summarise the estimation errors across replicates and all eight non-reference indicators, excluding the anchor loading, which is fixed to 1 in both fitted models. Model fit was compared using DIC and WAIC.

\subsection{Simulation Results}\label{subsec:sim-results}

\begin{figure}[H]
    \centering
    \includegraphics[width=\linewidth]{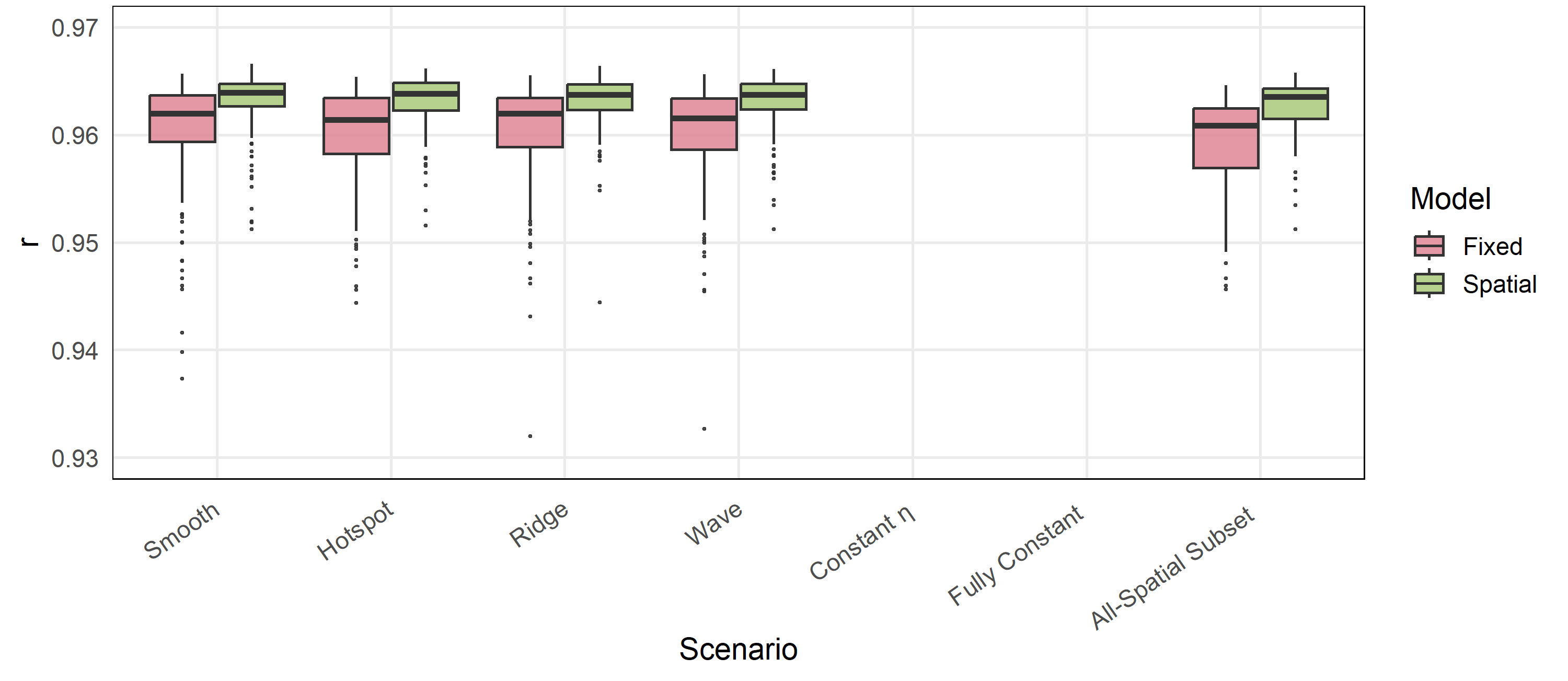}
    \caption{Distribution of Pearson correlation coefficients ($r$) between the estimated and generating latent fields for the fixed- and spatially varying-loading models in the non-constant-factor scenarios and the subset with all spatially varying loadings}
    \label{fig:sim-eta-cor}
\end{figure}

\begin{figure}[H]
    \centering
    \includegraphics[width=\linewidth]{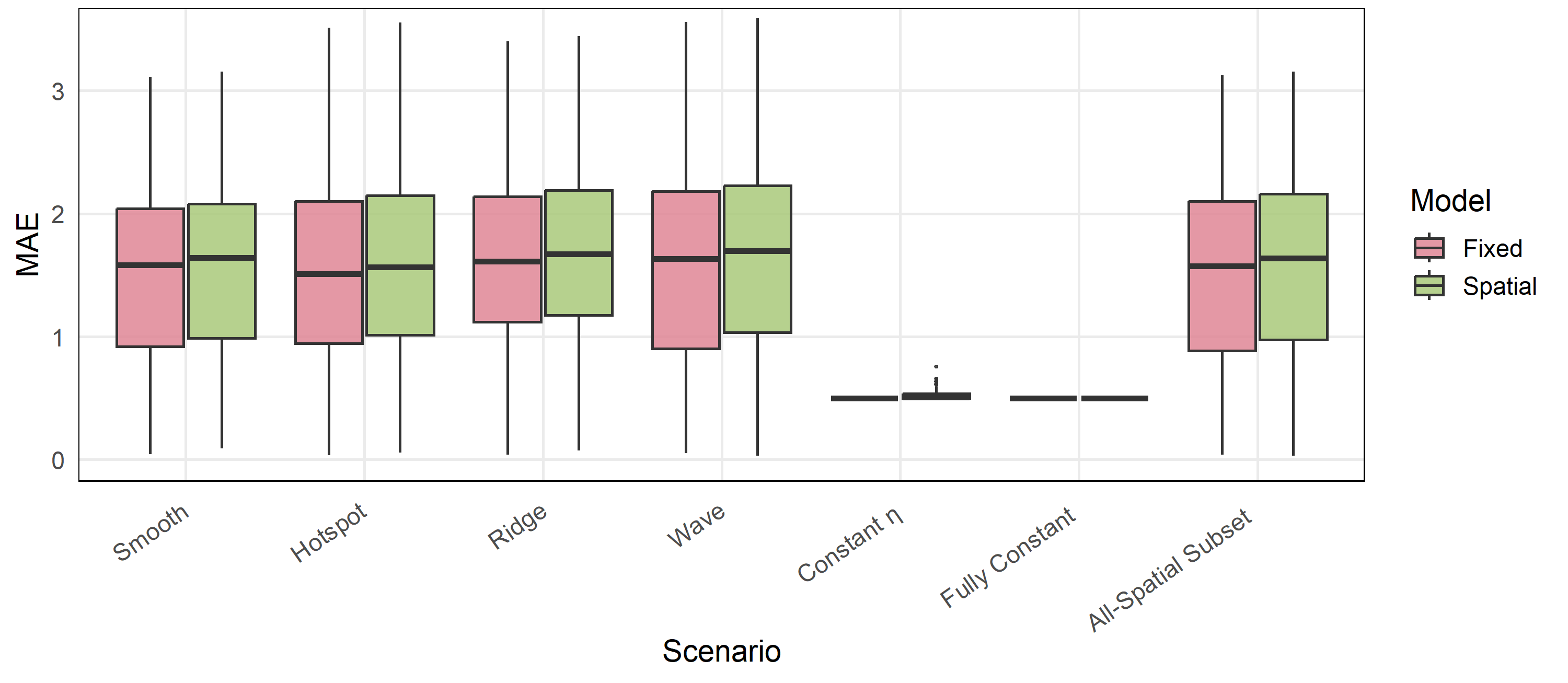}
    \caption{Distribution of the mean absolute error (MAE) in latent-factor recovery for the fixed- and spatially varying-loading models across the simulation settings}
    \label{fig:sim-eta-mae}
\end{figure}

Both models recovered the main spatial configuration of the latent factor in the four non-constant scenarios. Median correlations between the posterior mean and generating factor exceeded $0.96$ for each model (Figure~\ref{fig:sim-eta-cor}). The spatially varying-loading specification generally produced slightly higher correlations and less pronounced lower tails, including in the subset where all generated loadings varied spatially. The difference was less clear for MAE: the distributions largely overlapped, and the spatially varying model had somewhat larger median errors in several scenarios (Figure~\ref{fig:sim-eta-mae}). Thus, its ability to capture heterogeneity in the measurement relationships did not translate into a systematic improvement in the absolute recovery of the generating factor.

\begin{figure}[H]
    \centering
    \includegraphics[width=\linewidth]{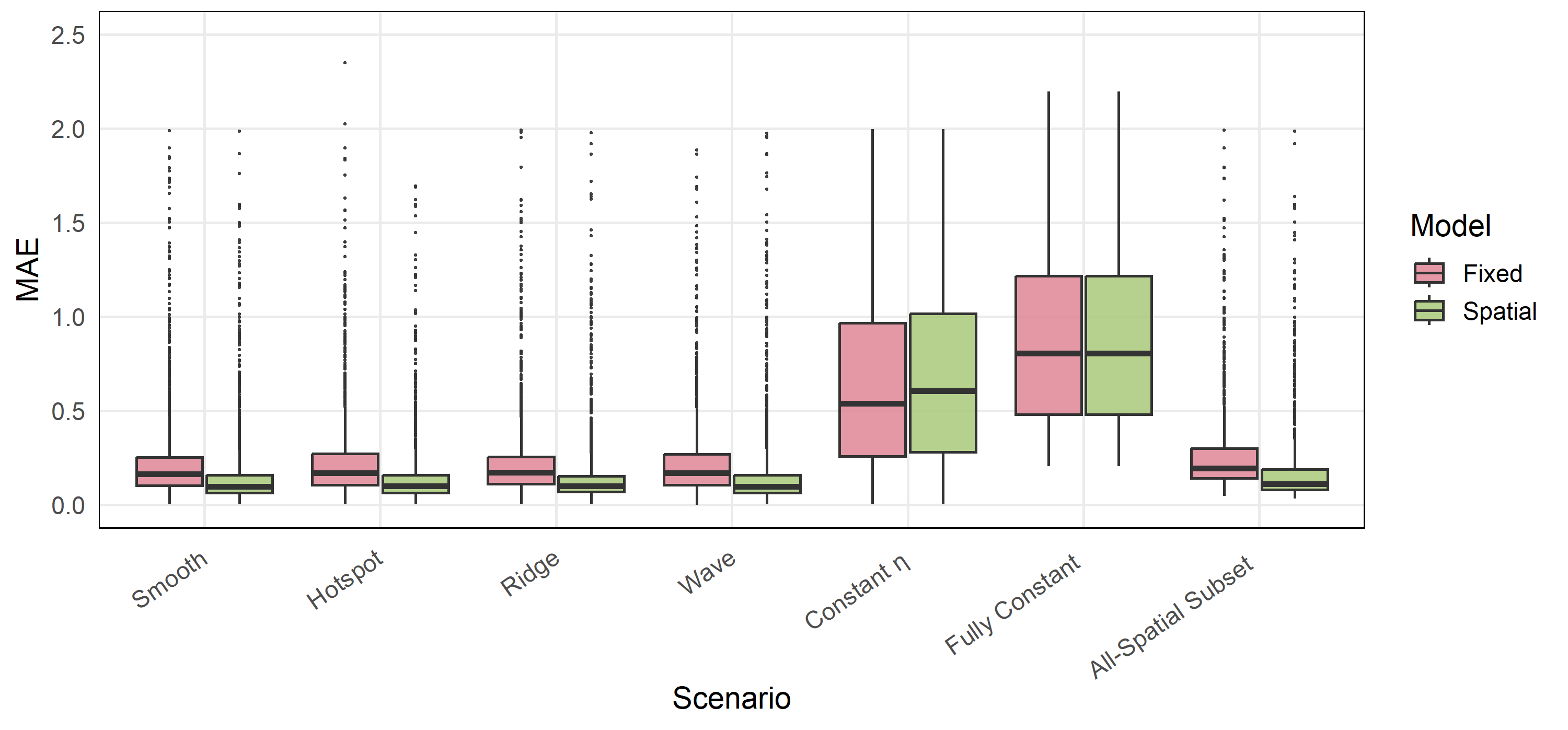}
     \caption{Distribution of the mean absolute error (MAE) in loading recovery for the fixed- and spatially varying-loading models across the simulation settings. The distributions include all non-reference indicators, excluding the anchor loading}
    \label{fig:sim-loading-mae}
\end{figure}

The advantage of the spatially varying specification was more apparent for the measurement loadings. In the four non-constant factor scenarios, its loading MAE was consistently lower than that of the fixed-loading model, with generally narrower distributions (Figure~\ref{fig:sim-loading-mae}). This pattern persisted in the subset with nine spatially varying generated loadings. Recovery was less satisfactory when the generating factor was constant, particularly in the fully constant scenario, where the data contain little information for separating a common factor from indicator-specific intercepts and loadings.

\begin{figure}[H]
    \centering
    \includegraphics[width=\linewidth]{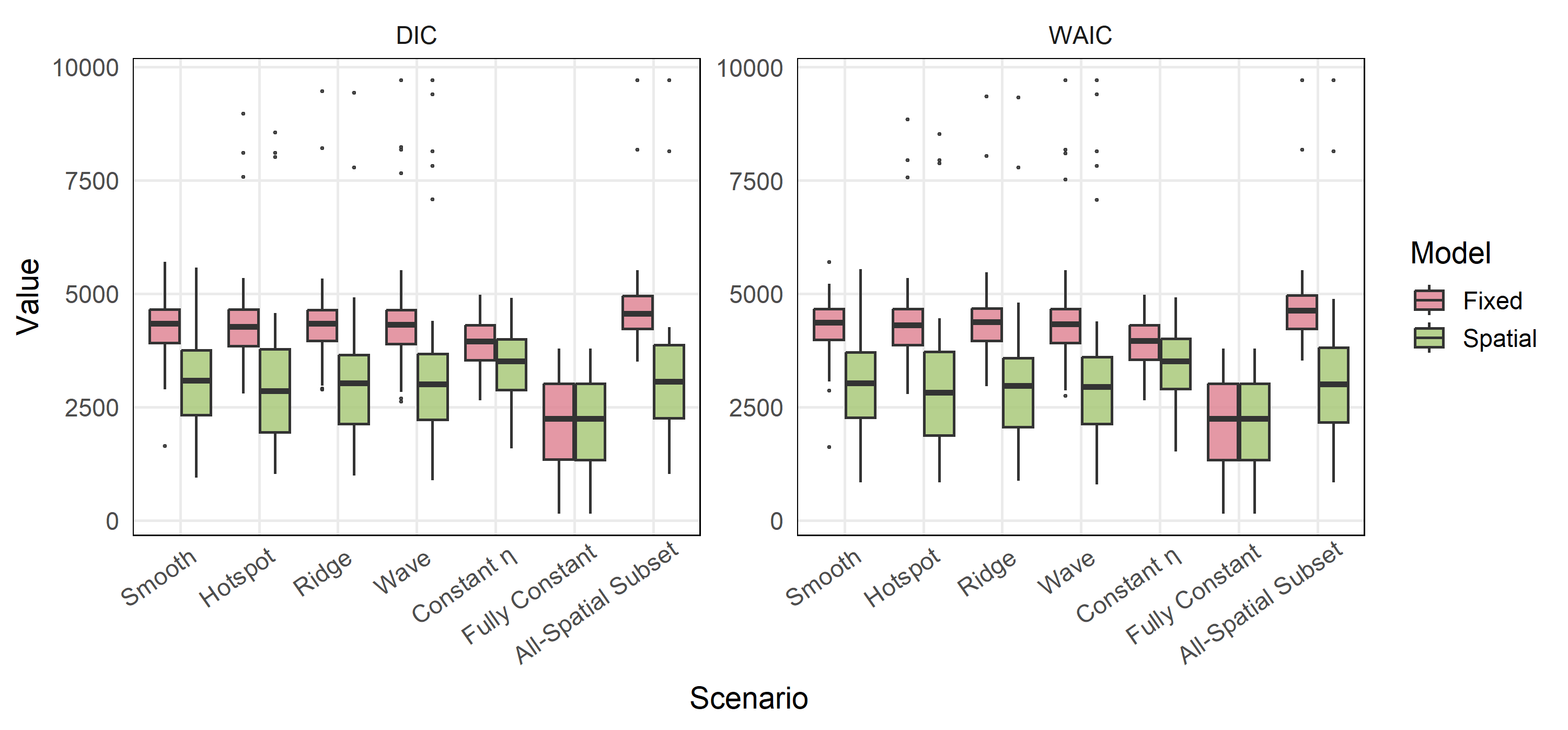}
    \caption{Distribution of the widely applicable information criterion (WAIC) and deviance information criterion (DIC) for the fixed- and spatially varying-loading models across the simulation settings}
    \label{fig:sim-waic-dic}
\end{figure}

The information criteria gave similar indications (Figure~\ref{fig:sim-waic-dic}). The spatially varying-loading model had lower median DIC and WAIC in the four scenarios with non-constant latent fields and in the subset with spatially varying loadings for all indicators. Differences were smaller when the generating factor was constant, and the two models performed similarly when both the factor and all loadings were constant. This behaviour is consistent with the regularisation induced by the PC priors assigned to the spatial loading deviations, which favour the base model corresponding to the absence of spatial variation in the loadings.

The simulation results suggest that the main advantage of allowing spatially varying loadings lies in the recovery of heterogeneous measurement relationships and in improved model fit. Improvements in latent-factor recovery are comparatively modest. The latter results should be interpreted in light of the different identifying constraints adopted in data generation and model estimation. Although differences in sign and overall scale are accounted for when evaluating factor recovery, spatial variation in the generating anchor loading may also affect the spatial configuration of the estimated factor.

\section{Discussion}\label{sec:disc}

In this work, we proposed a Bayesian spatial factor model for the construction of an environmental vulnerability index, allowing factor loadings to vary across spatial units. The application to the municipality of Bologna shows that the relationships between individual environmental indicators and the common latent factor vary across the study area. The decomposition of the loadings into global components and spatially structured deviations allows us to distinguish area-wide measurement relationships from their local variation. The latent factor can thus be interpreted as a relative measure of cumulative environmental pressures, defined by the selected variables and the identifying constraint, while the normalised absolute loadings provide a summary of the relative strength of the measurement relationships within each spatial unit. The latter should not, however, be interpreted as contributions to explained variance or as measures of the causal effect of individual indicators on environmental vulnerability.

The present work builds on the study by Badaloni et al. \cite{Badaloni2023ARome}, who constructed an environmental and climatic vulnerability index for the municipality of Rome using geographically weighted principal component analysis (GWPCA). Although both approaches account for spatial heterogeneity in the relationships among environmental variables, they differ in how this heterogeneity is represented. GWPCA estimates local principal components through geographically weighted covariance matrices \cite{Harris2011GeographicallyAnalysis}, whereas the proposed model allows the measurement relationships to vary spatially within a common latent dimension. Spatial dependence is explicitly represented through ICAR priors on both the latent factor and the loading deviations. An advantage of this formulation for the present application
is that spatial variation in the measurement relationships can be accommodated without losing the common reference scale needed to compare vulnerability across spatial units. Furthermore, the Bayesian formulation allows uncertainty in both the estimated index and the spatially varying loadings to be quantified directly through their posterior distributions.

The relevance of this uncertainty is evident in the case study, where the median width of the 95\% posterior rank interval is 55 positions among 185 cells, indicating substantial uncertainty in their relative ordering. The rank-based exceedance regions are therefore useful for identifying cells that are more likely than not to belong to the highest- or lowest-ranked groups and for examining uncertainty in their classification. In interpreting these posterior quantities, however, account should be taken of the approximations involved in the INLA approach and the iterative linearisation implemented in \texttt{inlabru}. 

The comparison with the spatially constant-loading model shows that allowing local measurement relationships to vary improves model fit according to DIC and WAIC, whereas the marginal likelihood favours the simpler specification. This disagreement may partly reflect the different ways in which these criteria account for model complexity and prior specification. The simulation study further suggests that the main benefit of allowing spatial variation in the loadings lies in the estimation of heterogeneous measurement relationships rather than in a substantial improvement in the recovery of the latent factor. Thus, the suitability of the more flexible specification also depends on whether the objective is primarily to construct a composite indicator or to investigate how its measurement relationships vary across space.

The additional flexibility provided by the spatially varying loadings does not, however, remove all dependence unexplained by the common factor. Residual diagnostics show that 13 of the 18 indicators retain significant positive spatial autocorrelation after adjustment for multiple testing. Cross-indicator associations also remain, particularly between related measures of air pollution and land cover. These patterns may reflect additional latent dimensions, indicator-specific spatial processes or correlated measurement errors.

Further limitations arise from the assumptions underlying the observation model. Although standardisation puts the variables on comparable numerical scales, it does not remove distributional features such as boundedness or skewness, which may affect the adequacy of the Gaussian assumption. The use of a common residual variance also assumes that the variability not explained by the latent factor is equal across variables.

A further aspect to consider is the identifying constraint, which requires the measurement relationship of the reference indicator to remain spatially constant. The anchor sensitivity analysis suggests that the main spatial pattern of the latent factor is relatively stable, whereas the decomposition of the measurement relationships into global and local components is more sensitive to this choice. These results suggest that the selection of the anchor variable can be guided not only by statistical considerations but also by the intended interpretation of the resulting index. In this respect, the choice of \emph{Urban Areas} in the present application reflects the interest in characterising environmental pressures associated with urbanisation.

The interpretation of the resulting index also depends on the spatial resolution and temporal coverage of the available data. Since the environmental variables refer to different observation periods, the estimated index summarises environmental conditions over these periods rather than representing a specific calendar year. Similarly, both the latent factor and the estimated loading surfaces may depend on the spatial resolution at which the environmental variables are aggregated.

The residual dependence observed in the case study motivates further investigation of the one-factor assumption. A possible methodological extension is to consider a spatial multi-factor model, in which different groups of environmental variables are represented by distinct but potentially correlated latent dimensions \cite{Ippoliti2012SpaceTimeVariables,Valentini2013ModelingModels}. Such an extension would require additional identification constraints to address rotational and scale indeterminacies and to ensure a consistent interpretation of the factors across locations. However, the construction of a single vulnerability index from multiple latent dimensions would require a further aggregation step, potentially complicating its interpretation and communication. The suitability of a multi-factor formulation should therefore be assessed in relation to the intended use of the resulting index.

For the present application, the availability of a single vulnerability index is particularly relevant to its intended use as an exposure variable in epidemiological models, as requested by ARPAE. A next step is therefore to investigate the association between environmental vulnerability and health outcomes, taking into account the uncertainty associated with the estimated index and its propagation into the subsequent analysis. Applications to other urban areas and spatial resolutions would also allow us to examine whether the geographical variation in the measurement relationships is specific to the present application.


\bibliography{sn-bibliography}

\section*{Statements and Declarations}

\bmhead{Funding} This work was supported by the project \textit{Cobenefici di salute ed equità a supporto dei piani di risposta ai cambiamenti climatici in Italia} [Health and Equity Co-Benefits in Support of Plans to Respond to Climate Change in Italy], funded by the Italian National Plan for Complementary Investments of the Ministry of Health, project code PREV-A-2022-12376994 (CUP J55I22004450001).

\bmhead{Competing Interests} The authors have no relevant financial or non-financial interests to disclose.

\bmhead{Author Contributions} All authors contributed to the study conception and design. Material preparation, data collection and analysis were performed by Marika D'Agostini. The statistical model was developed by Marika D'Agostini with the supervision of Massimo Ventrucci. The first draft of the manuscript was written by Marika D'Agostini, and all authors commented on previous versions of the manuscript. All authors read and approved the final manuscript.

\bmhead{Data availability} The data aggregated at the 1 km² spatial resolution are available at \url{https://github.com/marika-dagostini/bhlm-vulnerability-index}, except for the noise pollution data, which cannot be redistributed due to third-party data usage restrictions.

\bmhead{Code availability} 
All R scripts required to reproduce the computational workflow are available at \url{https://github.com/marika-dagostini/bhlm-vulnerability-index}. The repository also includes a web map for the interactive visualisation of the model outputs, available at \url{https://marika-dagostini.github.io/bhlm-vulnerability-index/}.

\bmhead{Ethics approval} Not applicable

\bmhead{Consent to participate} Not applicable

\newpage
\begin{appendices}
\noindent

\section{Environmental Data Sources and Preprocessing}
\label{app:data}

All environmental variables were referred to the $1\,\mathrm{km}\times1\,\mathrm{km}$ grid introduced in Section~\ref{sec:data}. Values were calculated over each entire grid cell, including the portions outside the administrative boundary where applicable. Depending on their original format and spatial resolution, the environmental data were rasterised, intersected or aggregated to this
common spatial support.

Urban and rural land shares were computed from the 2023 ISPRA land-use map at 10 m spatial resolution, while imperviousness was obtained by averaging values from the 2018 ISPRA soil-sealing map \cite{ISPRA2021Imperviousness} within each grid cell. Land surface temperature (LST) was represented by the posterior mean of the baseline spatial temperature field estimated using the Bayesian spatio-temporal model of D'Agostini et al. \cite{DAgostini2026BayesianSUHI}, fitted to summer Landsat 8 observations from 2013 to 2025 \cite{USGS2020Landsat}. The resulting estimates, available at 30 m spatial resolution, were averaged within each grid cell.

Air-pollution data were obtained from ARPAE and included annual mean PM$_{10}$ and PM$_{2.5}$ concentrations for 2009--2017 and 2023, annual mean NO$_2$ concentrations for 2016--2019, and annual maximum eight-hour mean O$_3$ concentrations for 2016--2019. For each pollutant, the available annual maps were averaged to obtain a single spatial surface. PM$_{10}$ and PM$_{2.5}$ maps for the intervening years (2018--2022) were not available in the source data.

Two variables describe flood-related conditions. Observed flood exposure was calculated as the area within each cell covered by the union of mapped inundation perimeters from the May 2023 and September--October 2024 events \cite{RegioneEmilia-Romagna2025AlluvioneRicostruzione,
RegioneEmilia-Romagna2026EventiRicostruzione}. Hydraulic hazard was represented by the percentage of each cell covered by areas classified as \emph{low hydraulic hazard} in the 2022 regional Flood Risk Management Plan maps \cite{RegioneEmilia-Romagna2026PianoAlluvioni}.

Environmental noise was derived from the 2022 strategic noise map of the Bologna agglomeration \cite{AIRISS.r.l.2022Mappa2022}. Representative decibel values were assigned to the classified day-evening-night noise levels ($L_{\mathrm{den}}$) and aggregated within each cell using area weights on the acoustic-energy scale.

Road densities were calculated separately for highways, primary roads, secondary roads and local roads using 2025 OpenStreetMap data \cite{OpenStreetMap2025}. For each road category, density was defined as the total road length within each grid cell per square kilometre.

Vegetation was characterised by the Normalised Difference Vegetation Index (NDVI), obtained from quality-filtered Landsat 8 surface-reflectance imagery \cite{USGS2020Landsat}, and the Leaf Area Index (LAI), obtained from the MODIS MCD15A3H product \cite{Myneni2021MODIS}. Both indices were averaged over valid observations acquired between April and October in 2013--2025 and subsequently aggregated to the reference grid. Finally, green-space area per inhabitant was derived from OpenStreetMap polygons and 2025 WorldPop population estimates \cite{Bondarenko2025ConstrainedV1}.

\newpage
\section{Model Implementation Using \texttt{inlabru}}
\label{app:tutorial}

The Bayesian spatial factor model defined in Equations~\ref{eq:model}--\ref{eq:priors-alpha-beta2} was implemented in R using the \texttt{inlabru} package \cite{Bachl2019Inlabru:Data}. Unlike standard latent Gaussian models fitted directly through \texttt{R-INLA}, the proposed model includes a non-linear predictor involving the product of two unknown latent quantities: the spatially varying loading $\Lambda_{i,k}$ and the latent vulnerability factor $\eta_i$. The implementation therefore requires a framework capable of accommodating non-linear relationships among latent model components.

The implementation can be organised into four main steps: preparing the observation data, defining the latent components and their priors, constructing the non-linear predictor, and fitting the model.

\paragraph{Step 1: Data organisation}

The original dataset consists of $N$ spatial units, each representing a $1~\mathrm{km}^2$ grid cell, with $K$ observed environmental indicators and the coordinates of the cell centroids. Before fitting the model, the observed variables are standardised to have zero mean and unit variance, ensuring comparability across indicators.

Unlike a conventional regression dataset with one observation per spatial unit, the proposed factor model involves $K$ measurements for each cell, all linked to a common latent vulnerability factor. The data are therefore reorganised from wide to long format, yielding $N\times K$ observations. Each row contains the standardised value of one indicator, a spatial index identifying the corresponding grid cell, and a variable index identifying the observed indicator.

In R, this transformation is performed as follows:
\begin{lstlisting}[language=R]
# read data
data = read_sf("data_municipality_Bologna.gpkg")

# list of variables to be included in the indicator 
vars = c("urban", "rural", "imperv", "lst",
         "pm10", "pm2.5", "no2", "o3",
         "alluv_m2", "area_lhp", "noise_log", 
         "dens_autos", "dens_prima", "dens_secon", "dens_local",
         "ndvi", "lai",  "green_per_capita")
N = nrow(data)
K = length(vars)

# standardise the observed indicators
Ymat = data %>%
  sf::st_drop_geometry() %>%
  dplyr::select(dplyr::all_of(vars)) %>%
  as.matrix()

Y_std = scale(Ymat, center = TRUE, scale = TRUE)

# ensure that each grid cell has a unique spatial index
data$id = seq_len(N)

# reshape to long format
data_long = data.frame(id = rep(data$id, times = K),
                       var = rep(vars, each = N),
                       yobs = as.vector(Y_std))

data_long$var_id = match(data_long$var, vars)
\end{lstlisting}

The use of \texttt{as.vector(Y\_std)} is consistent with the column-wise organisation of matrices in R, ensuring that the observations are ordered by indicator. The variable index \texttt{var\_id} is then used to define indicator-specific intercepts, while \texttt{id} ensures that measurements belonging to the same cell share the corresponding latent vulnerability factor.

Spatial dependence is introduced through a neighbourhood graph based on the grid-cell polygons. Specifically, the adjacency structure is defined using rook contiguity, whereby two cells are considered neighbours if they share a boundary segment:
\begin{lstlisting}[language=R]
# construct the spatial neighbourhood graph
data = sf::st_make_valid(data)

# Rook adjacency
nb = spdep::poly2nb(as(data, "Spatial"), queen = FALSE)

# convert adjacency information to an INLA graph
adj_file = file.path(tempdir(), "gridr.adj")
spdep::nb2INLA(file = adj_file, nb = nb)
g = INLA::inla.read.graph(adj_file)
\end{lstlisting}

The resulting graph \texttt{g} defines the neighbourhood relationships used by the ICAR priors assigned to the latent vulnerability factor and the spatial deviations in the loadings.

Finally, indicator variables are created to associate each observation with its corresponding loading in the non-linear predictor. The first indicator, \emph{Urban Areas}, is selected as the anchor variable, with its loading fixed to one:
\begin{lstlisting}[language=R]
# anchor variable (var_id = 1)
data_long$is_anchor = as.integer(data_long$var_id == 1)

# indicator columns for the remaining variables
for (k in 2:K) {
  data_long[[paste0("is_v", k)]] = 
        as.integer(data_long$var_id == k)
}
\end{lstlisting}

These indicator columns allow the predictor to select the appropriate global and spatial loading components for each observation. The anchor variable is treated separately to enforce the identification constraint, while the remaining indicators are associated with unknown loadings estimated by the model.

\paragraph{Step 2: Prior specification and latent components}

The latent model components are defined through the \texttt{components} argument of \texttt{bru()}. Each component is assigned a name, an index or input variable, a latent model type, and, where required, a prior specification.

Within this framework, the degree of regularisation is controlled through the PC priors described in Equations~\ref{eq:pc-priors-alpha}--\ref{eq:pc-priors-delta}. The corresponding R specifications are:

\begin{lstlisting}[language=R]
alpha_hyper = list(prec = list(prior = "pc.prec",
                               param = c(0.5, 0.05)))
eta_hyper   = list(prec = list(prior = "pc.prec",                                           param = c(1, 0.05)))
delta_hyper = list(prec = list(prior = "pc.prec",                                           param = c(1, 0.05)))
\end{lstlisting}

The \texttt{pc.prec} prior is parameterised through the scale threshold and the corresponding upper-tail probability of the standard deviation. The precision of the global loading deviations is instead fixed through \texttt{prec\_beta = 0.25}.

The model components are then specified as follows (repeated terms are omitted for brevity):

\begin{lstlisting}[language=R]
cmp = ~ -1 + alpha(var_id, model = "iid", hyper = alpha_hyper) +
  eta(id, model = "besag", graph = g,
      constr = TRUE, scale.model = TRUE,
      hyper = eta_hyper) +
  beta2(1, model = "linear",
        mean.linear = 0, prec.linear = prec_beta) +
  # ... beta3, ..., beta18
  delta2(id, model = "besag", graph = g,
         constr = TRUE, scale.model = TRUE,
         hyper = delta_hyper) +
  # ... delta3, ..., delta18
\end{lstlisting}

The initial \texttt{-1} suppresses the default intercept, which is replaced by the variable-specific component \texttt{alpha}. This component assigns an intercept to each of the $K$ indicators, with a shared precision hyperparameter.

The component \texttt{eta} represents the common latent vulnerability factor and follows an ICAR model, specified through \texttt{model = "besag"}. The arguments \texttt{constr = TRUE} and \texttt{scale.model = TRUE} impose the centring constraint and scale the intrinsic spatial model, respectively.

For each non-anchor indicator, the global loading deviation is represented by a scalar component \texttt{beta}, while the spatial deviation is represented by a separate ICAR component \texttt{delta}. Both are defined only for $k=2,\dots,K$, ensuring that the anchor variable retains its fixed loading of one. Each spatial deviation is constrained and scaled consistently with the latent vulnerability field.

An important feature of this specification is that the latent factor, global loading deviations, and spatial loading deviations are defined independently at the component level. Their interaction is introduced only when constructing the observation predictor.

\paragraph{Step 3: Non-linear predictor construction}

Once the latent components have been defined, the measurement equation is translated into the \texttt{formula} argument. For each observation, the corresponding loading is constructed by combining the fixed reference value, the variable-specific global deviation, and the spatial deviation, while the anchor loading remains fixed at one.

The resulting loading is then multiplied by the latent vulnerability factor. In \texttt{inlabru}, this relationship can be specified directly through an R expression:

\begin{lstlisting}[language=R]
formula = yobs ~ alpha +
  I( (is_anchor * 1 +
        is_v2 * (1 + beta2 + delta2) +
        is_v3 * (1 + beta3 + delta3) +
        # ... remaining indicators
        is_v18 * (1 + beta18 + delta18)) * eta )
\end{lstlisting}

The indicator columns ensure that each observation is associated with the appropriate loading. Since exactly one indicator column is active for each row, the expression selects the loading corresponding to the observed variable and multiplies it by the latent vulnerability factor of the relevant grid cell.

The resulting predictor therefore reproduces the measurement structure of the proposed factor model, including both the global and spatially varying loading components. Crucially, \texttt{inlabru} treats the multiplication between loadings and the latent factor as a non-linear function of the underlying latent components and handles its iterative linearisation internally.

\paragraph{Step 4: Model fitting}

The final step combines the component specification, non-linear predictor, observed data, and likelihood within \texttt{bru()}. A Gaussian observation model is adopted, with the residual precision assigned the PC prior defined in Equation~\ref{eq:pc-priors-epsilon}.

\begin{lstlisting}[language=R]
model = bru(
  components = cmp, formula = formula,
  data = dataset, family = "gaussian",
  control.family = list(
    hyper = list(prec = list(prior = "pc.prec", 
            param = c(1, 0.05)))),  # P(sigma_error > 1) = 0.05
  options = list(
    control.compute = list(dic = TRUE, waic = TRUE, cpo = TRUE)))
\end{lstlisting}

The \texttt{control.compute} argument requests the Deviance Information Criterion (DIC) \cite{Spiegelhalter2014TheOn}, Watanabe--Akaike Information Criterion (WAIC) \cite{Watanabe2010AsymptoticTheory}, and conditional predictive ordinates (CPOs) \cite{Pettit1990TheDistribution}, which are subsequently used for model assessment and comparison.

During estimation, \texttt{inlabru} constructs successive linear approximations to the non-linear predictor and uses INLA to approximate the posterior distribution of the latent components and hyperparameters. The resulting fitted model provides posterior summaries of the vulnerability factor, global loading deviations, and spatially varying loading components, from which the complete loadings and other quantities of interest can be derived.

\newpage
\section{Additional Results}

\vspace*{1.5cm}
\begin{figure}[H]
    \centering
    \includegraphics[width=\linewidth]{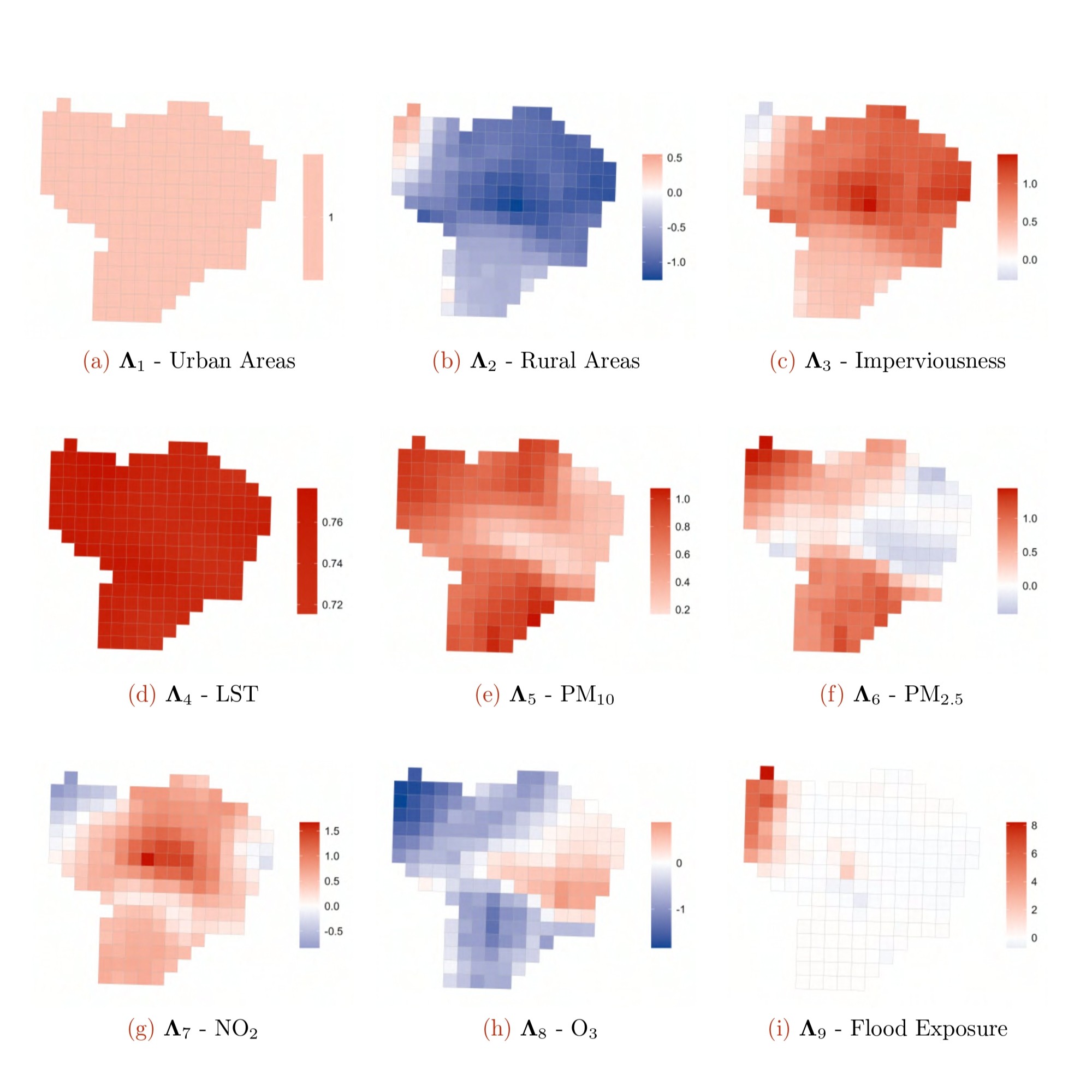}
    \caption{Posterior means of the spatially varying loadings $\boldsymbol\Lambda_{k}$}
    \label{fig:loadings}
\end{figure}

\newpage
\vspace*{3cm}
\begin{figure}[H]
    \ContinuedFloat
    \centering
    \includegraphics[width=\linewidth]{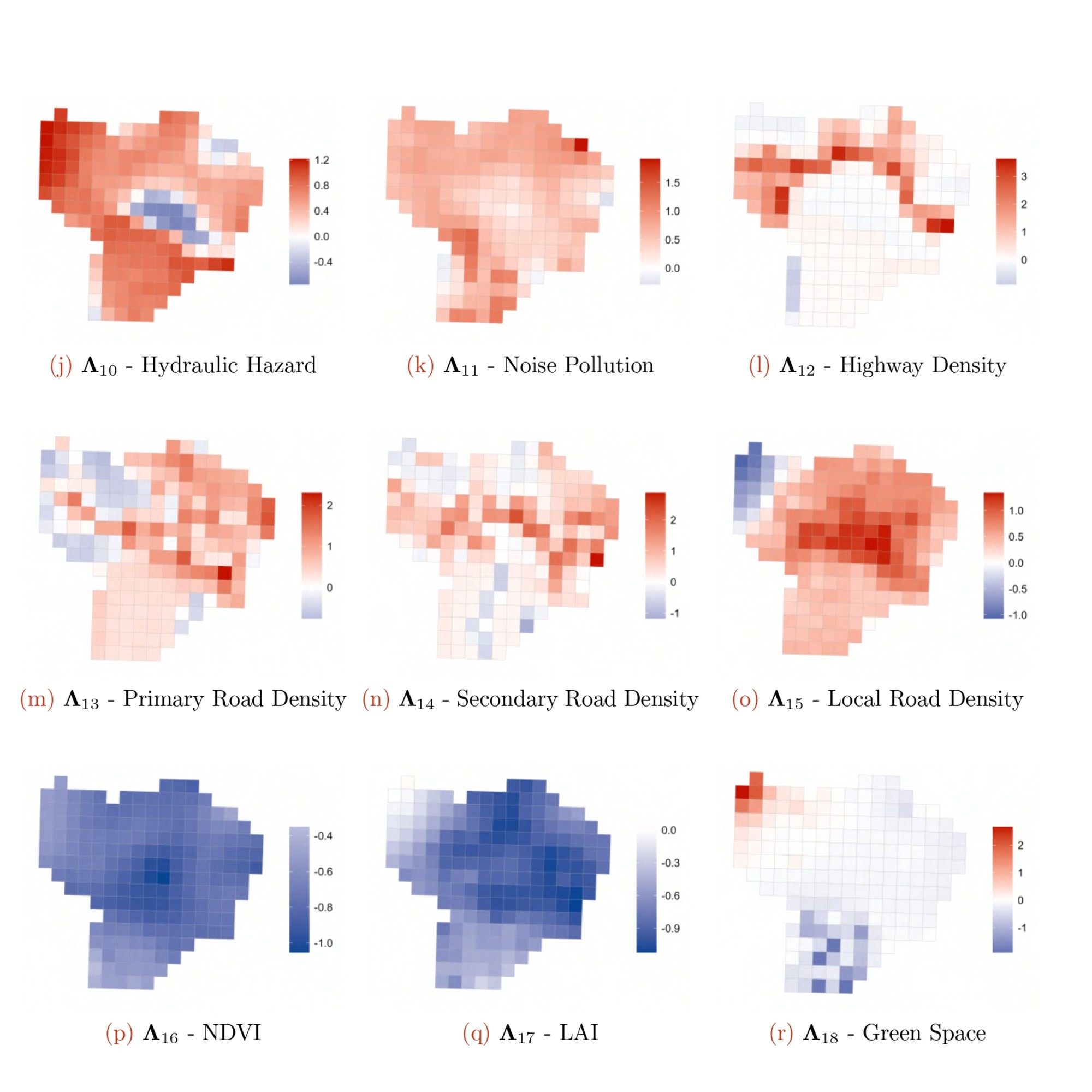}
    \caption[]{Posterior means of the spatially varying loadings $\boldsymbol\Lambda_{k}$, continued}
    \label{fig:loadings-2}
\end{figure}

\begin{figure}[H]
    \centering
    \includegraphics[width=\linewidth]{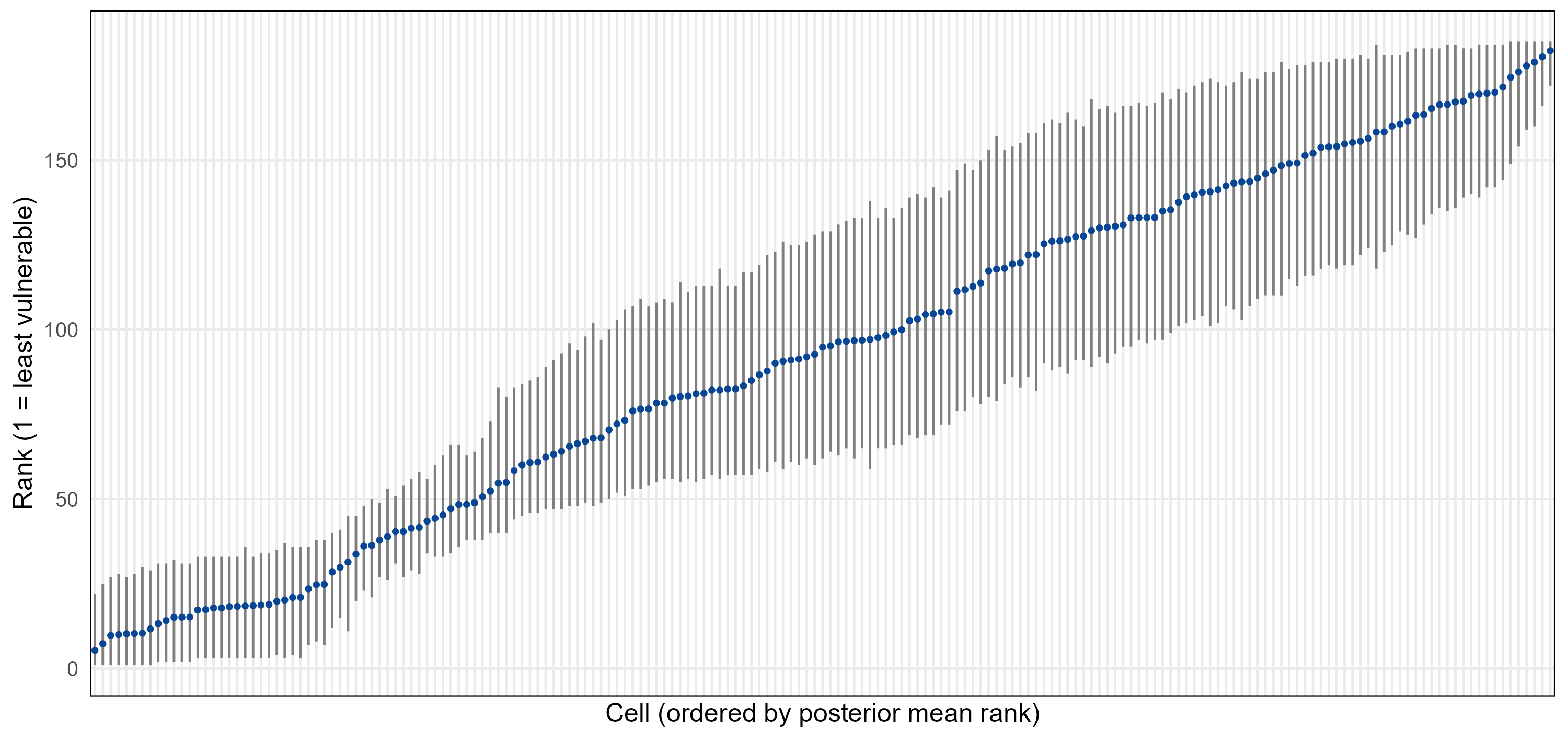}
    \caption{Posterior mean rank of each grid cell with its 95\% credible interval, computed from 1000 posterior draws of $\boldsymbol{\eta}$}
    \label{fig:rank-caterpillar}
\end{figure}

\begin{figure}[H]
    \centering
    \includegraphics[width=\linewidth]{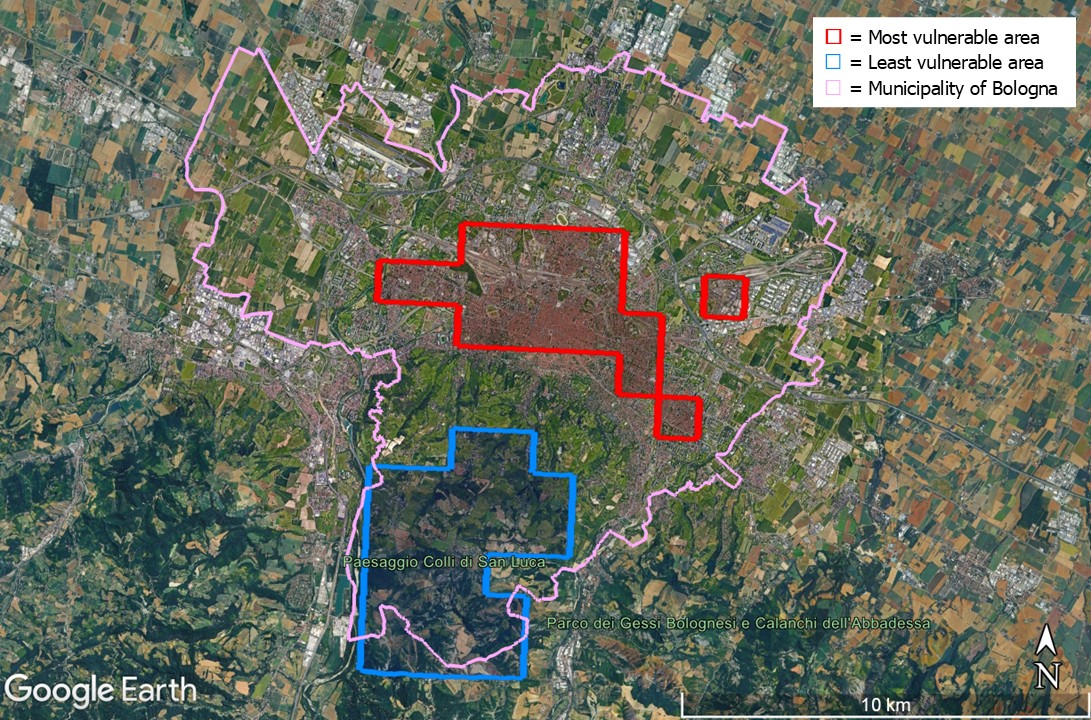}
    \caption{Spatial extent of cells with posterior probability greater than 0.5 of belonging to the 20 most vulnerable cells $\mathcal E^{+}$(red) or to the 20 least vulnerable cells $\mathcal E^{-}$ (blue)}
    \label{fig:vulnerability-areas}
\end{figure}

\begin{figure}[H]
    \centering
    \includegraphics[width=\linewidth]{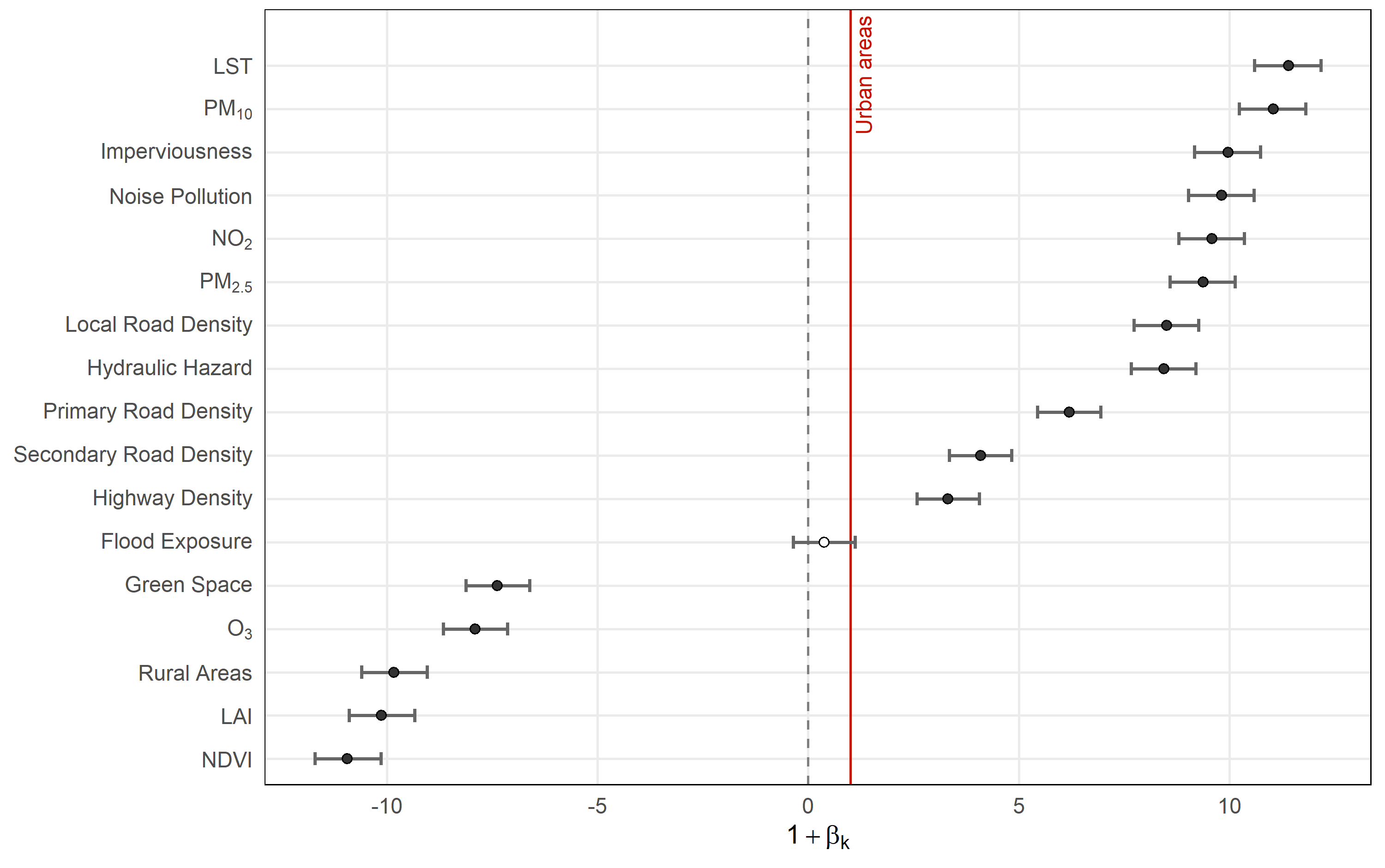}
    \caption{Posterior means and 95\% credible intervals for the variable-specific global loadings $1+\beta_k$ in the model with fixed loadings}
    \label{fig:vuln-betas-fixed}
\end{figure}

\begin{figure}[H]
    \centering
    \includegraphics[width=0.93\linewidth]{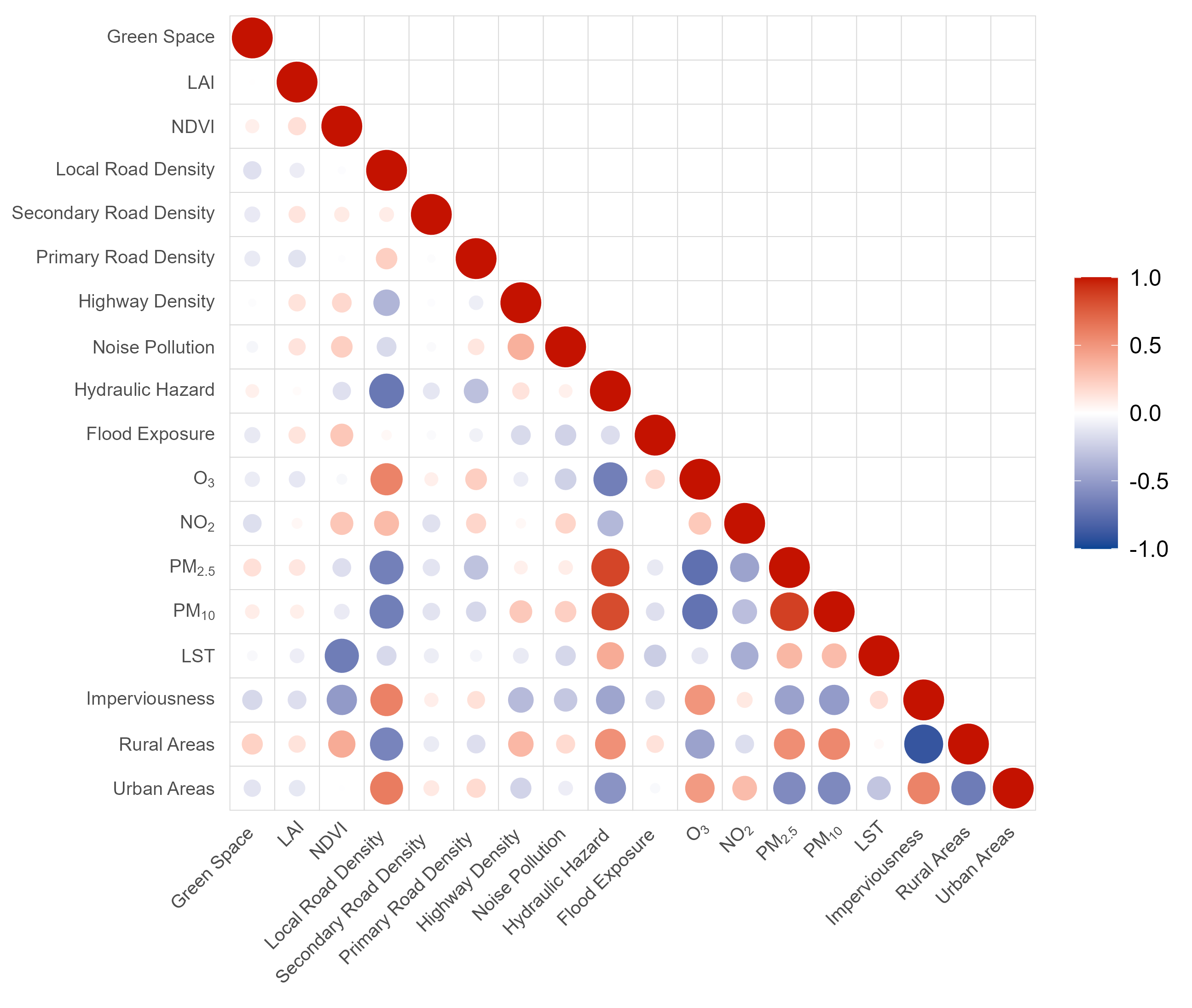}
    \caption[Pearson correlation between the posterior-mean residuals]{Pearson correlation between the posterior-mean residuals of each pair of variables, computed at the same grid cell}
    \label{fig:residual-cross-correlation}
\end{figure}

\newpage

\section{Anchor Sensitivity Analysis}\label{sec::anchor-sensitivity-results}

We examined the effect of the identifying constraint by refitting the model with each of the 18 indicators serving in turn as the anchor. The baseline specification fixes the loading of \emph{Urban Areas} to one, while the other model components and prior settings were retained in the alternative fits. Changing the anchor does more than alter the scale of the factor: the chosen indicator is also assigned a spatially constant loading. We therefore assess the agreement between fitted spatial patterns rather than comparing latent-factor values on their original scales.

Model fit was summarised by the deviance information criterion (DIC), the widely applicable information criterion (WAIC), and the negative mean log conditional predictive ordinate (CPO),

\begin{equation}\label{eq:neg-mean-cpo}
-\overline{\log(\mathrm{CPO})}
=-\frac{1}{M}\sum_{m=1}^{M}\log(\mathrm{CPO}_m),
\end{equation}

where $M$ is the number of observation-level CPO values included in the calculation. Smaller values indicate better fit or predictive performance under the respective criterion. To assess the stability of the latent spatial pattern, we compared the posterior mean factor field under each alternative anchor with the baseline field using Pearson correlation ($r$) and Spearman rank correlation ($\rho$). We also calculated the mean absolute error (MAE) after centring and scaling each posterior mean field separately. If $a$ denotes an anchor specification, these quantities are

\begin{align}\label{eq:anchor-standardised-mae}
\widetilde\eta_i^{(a)}
&=\frac{\hat\eta_i^{(a)}-\overline{\hat\eta}^{(a)}}{s(\hat{\boldsymbol\eta}^{(a)})},
\\
\operatorname{MAE}^{(a)}
&=\frac{1}{N}\sum_{i=1}^{N}
\left|\widetilde\eta_i^{\mathrm{base}}-\widetilde\eta_i^{(a)}\right|,
\end{align}

where $s(\cdot)$ is the sample standard deviation across spatial units. The correlations describe agreement in the spatial pattern or ordering, while the standardised MAE measures cell-level differences after removing shifts and positive scale changes.

\begin{table}
\centering
\caption{Model-fit criteria and stability of the posterior mean latent factor under alternative anchor choices. Pearson correlation ($r$), Spearman rank correlation ($\rho$) and standardised MAE are calculated relative to the \emph{Urban Areas} baseline}
\label{tab:anchor-sensitivity}
\setlength{\tabcolsep}{4pt}
\begin{tabular}{lrrrrrr}
\toprule
Anchor indicator & WAIC & DIC & $-\overline{\log(\mathrm{CPO})}$ & $r$ & $\rho$ & MAE \\
\midrule
Urban Areas & 5652.75 & 5860.18 & 0.96 & 1.00 & 1.00 & 0.00 \\
Rural Areas & 6703.14 & 6671.57 & 1.01 & 0.93 & 0.83 & 0.26 \\
Imperviousness & 5925.27 & 6085.11 & 0.98 & 0.99 & 0.98 & 0.13 \\
LST & 6046.06 & 5853.06 & 0.92 & 0.97 & 0.94 & 0.18 \\
PM$_{10}$ & 5965.54 & 5778.87 & 0.90 & 0.96 & 0.90 & 0.23 \\
PM$_{2.5}$ & 6653.44 & 6464.87 & 1.01 & 0.95 & 0.87 & 0.25 \\
NO$_2$ & 6433.19 & 6280.50 & 0.98 & 0.98 & 0.95 & 0.17 \\
O$_3$ & 6799.09 & 6738.18 & 1.03 & 0.98 & 0.98 & 0.16 \\
Flood Exposure & 6228.68 & 6173.57 & 0.94 & 0.88 & 0.80 & 0.63 \\
Hydraulic Hazard & 6065.63 & 6216.46 & 1.00 & 0.94 & 0.87 & 0.27 \\
Noise Pollution & 6304.70 & 6126.48 & 0.96 & 0.96 & 0.92 & 0.20 \\
Highway Density & 6607.24 & 6531.12 & 1.00 & 0.95 & 0.89 & 0.23 \\
Primary Road Density & 6455.92 & 6321.20 & 0.98 & 0.97 & 0.95 & 0.18 \\
Secondary Road Density & 6614.60 & 6504.64 & 1.00 & 0.96 & 0.94 & 0.22 \\
Local Road Density & 6156.03 & 6280.87 & 1.00 & 0.99 & 0.97 & 0.12 \\
NDVI & 6157.84 & 6164.72 & 0.93 & 0.97 & 0.92 & 0.19 \\
LAI & 6609.29 & 6585.06 & 1.00 & 0.95 & 0.88 & 0.22 \\
Green Space & 6217.91 & 6335.89 & 0.95 & 0.96 & 0.93 & 0.22 \\
\bottomrule
\end{tabular}
\end{table}

The posterior mean factor retained a broadly similar spatial pattern across anchor specifications (Table~\ref{tab:anchor-sensitivity}). Pearson correlations with the baseline ranged from $0.88$ to $0.99$, and Spearman correlations from $0.80$ to $0.98$. The closest agreement was obtained with \emph{Imperviousness} ($r=0.99$, $\rho=0.98$) and \emph{Local Road Density} ($r=0.99$, $\rho=0.97$). The largest discrepancy arose when \emph{Flood Exposure} was selected as the anchor ($r=0.88$, $\rho=0.80$, MAE $=0.63$). For all other alternative anchors, the standardised MAE was below $0.30$.

The fit criteria did not favour the same anchor. \emph{Urban Areas} produced the lowest WAIC ($5652.75$), whereas \emph{PM$_{10}$} yielded the lowest DIC ($5778.87$) and negative mean log-CPO ($0.90$). Thus, the relative stability of the estimated factor surface does not imply that the likelihood-based summaries are insensitive to the identifying choice.

\begin{figure}[htbp]
\centering
\includegraphics[width=\linewidth]{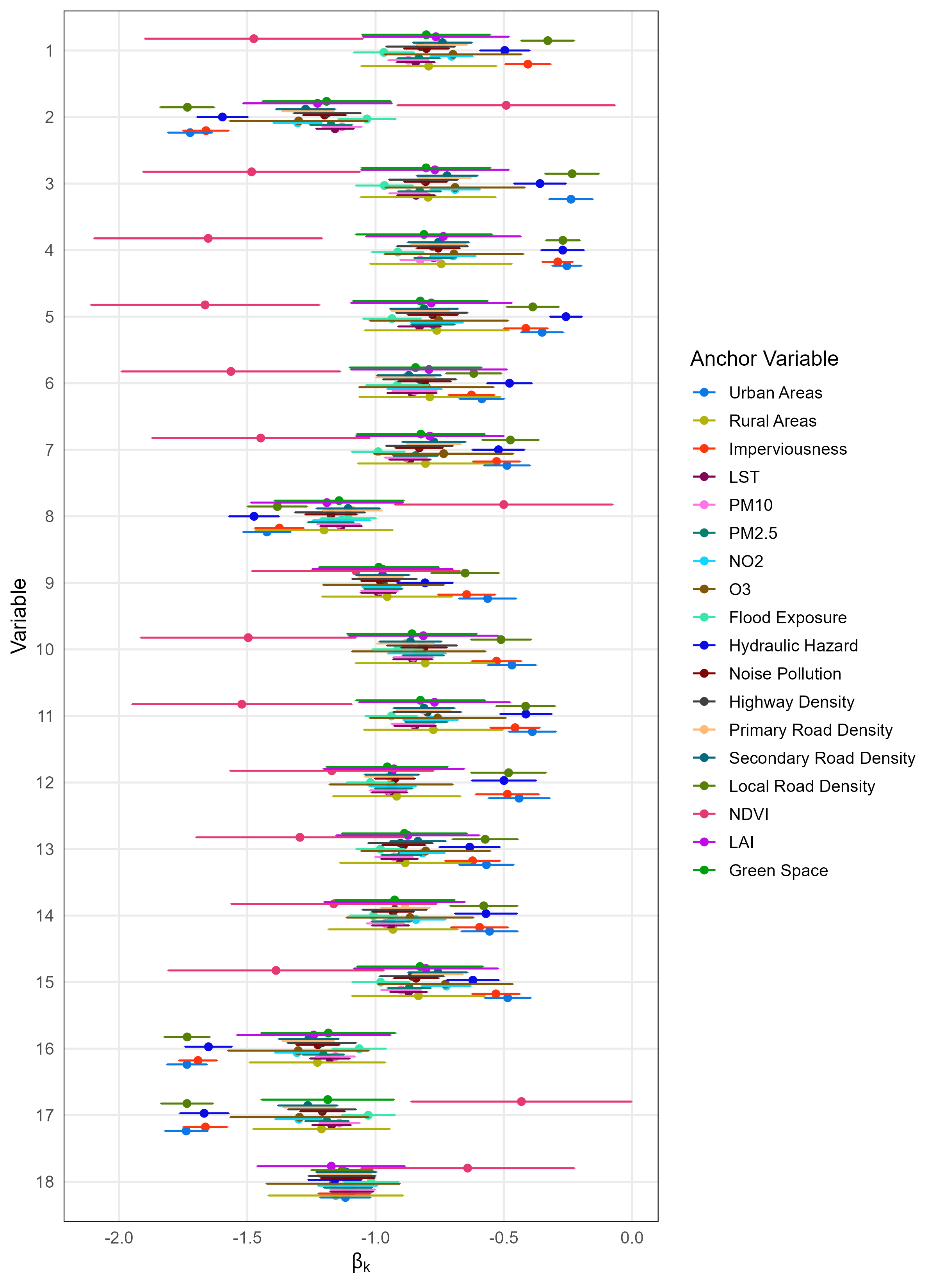}
\caption{Posterior means and 95\% credible intervals of global loading parameters under alternative anchor specifications. The interpretation of each parameter depends on the reference indicator}
\label{fig:vuln_sens_anchor_betas}
\end{figure}

\begin{figure}[htbp]
\centering
\includegraphics[width=\linewidth]{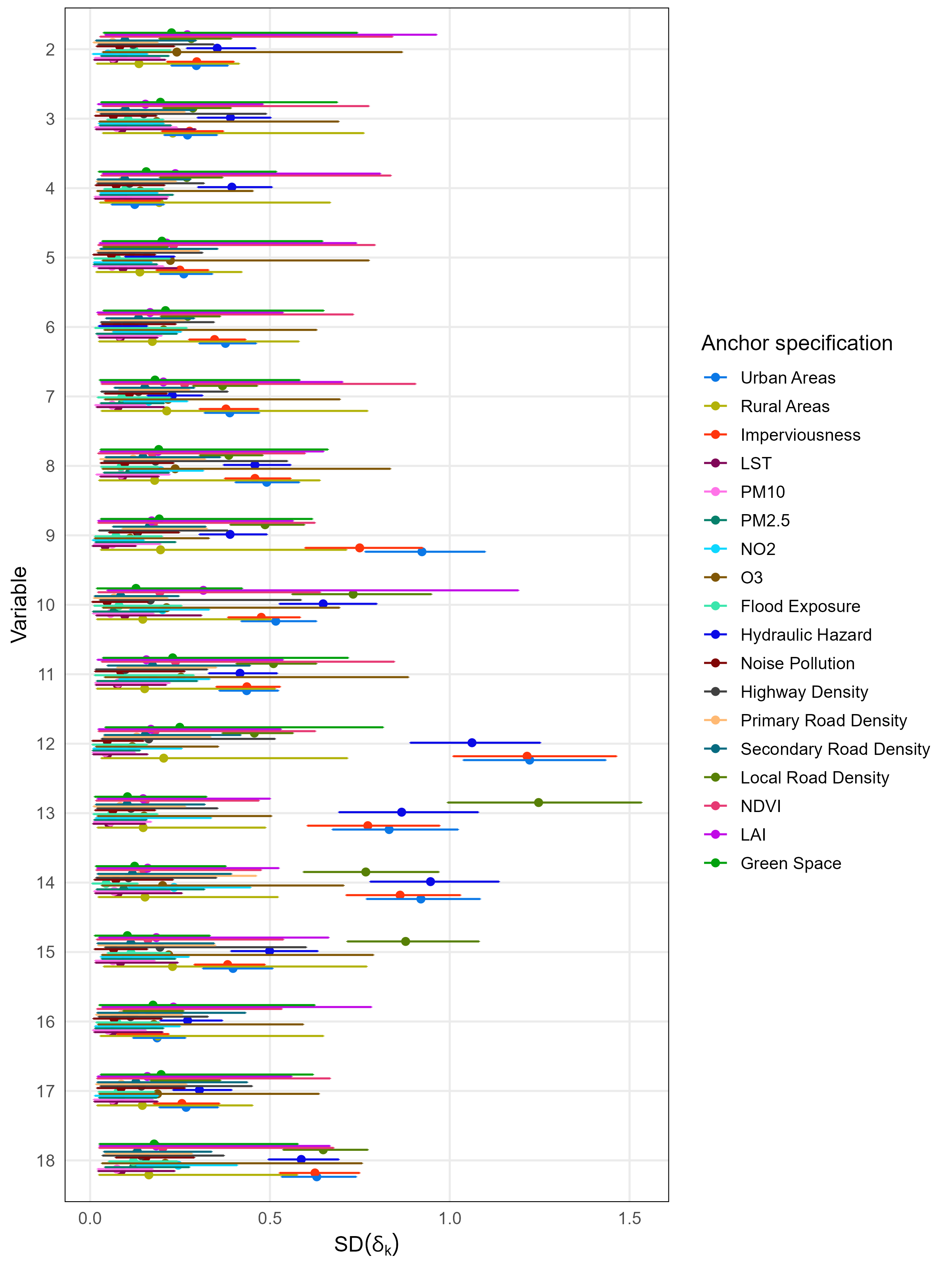}
\caption{Posterior summaries of the spatial standard deviations of the loading-deviation fields under alternative anchor specifications}
\label{fig:vuln_sens_anchor_lambda_sd}
\end{figure}

\begin{figure}[htbp]
\centering
\includegraphics[width=\linewidth]{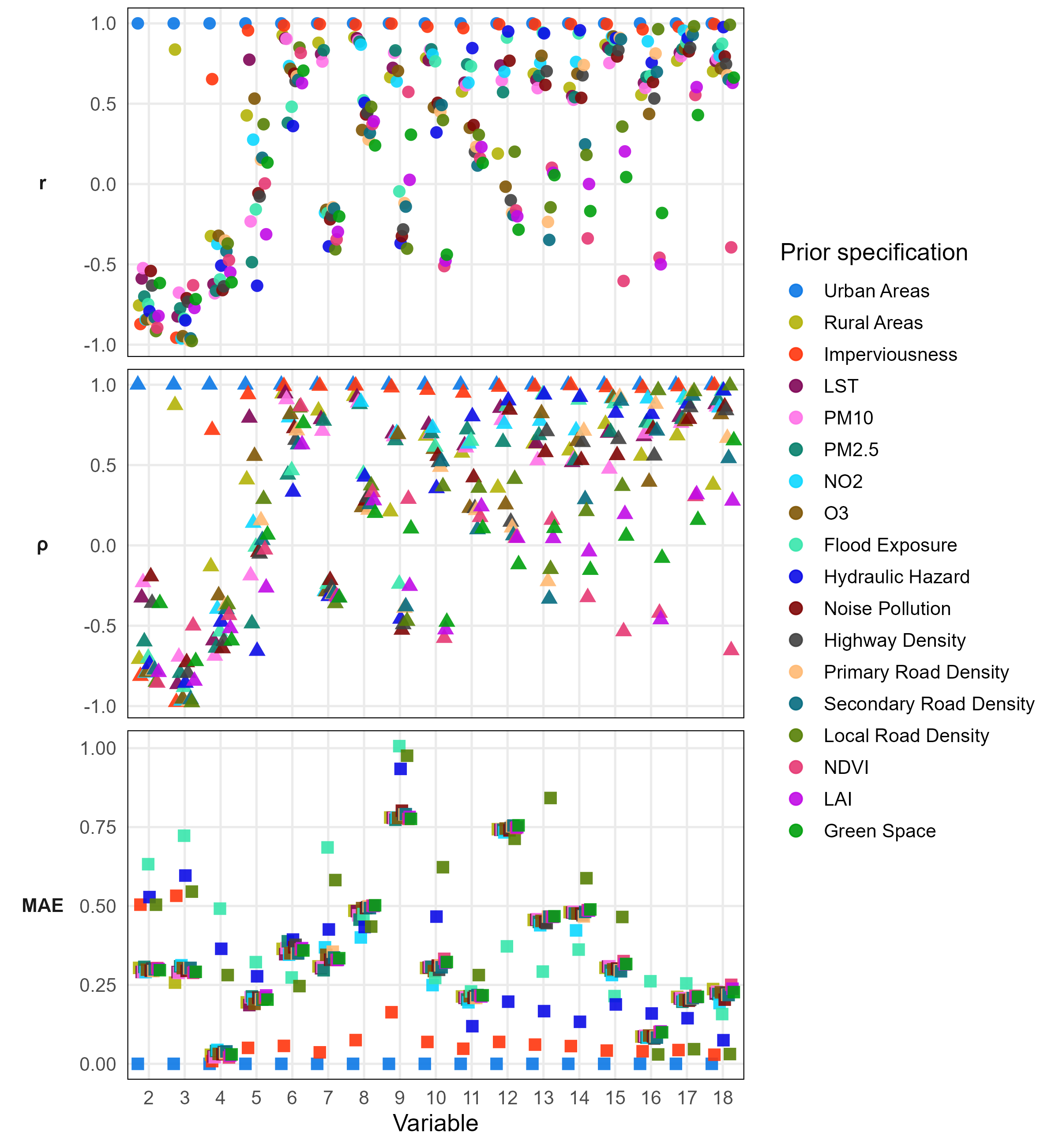}
\caption{Sensitivity of loading-deviation fields to the anchor choice, measured by Pearson correlation, Spearman correlation and standardised MAE relative to the baseline specification. Comparisons involving fields fixed by anchoring should be interpreted separately}
\label{fig:vuln-sensitivity-anchor-metric}
\end{figure}

The loading parameters were less stable than the factor surface. The estimated area-wide loadings changed with the anchor, as expected because their values are expressed relative to the indicator whose loading is fixed to 1 (Figure~\ref{fig:vuln_sens_anchor_betas}). Changes were also observed in the spatial dispersion and configuration of the loading-deviation fields, with some indicators showing weak or negative cross-model correlations (Figures~\ref{fig:vuln_sens_anchor_lambda_sd} and~\ref{fig:vuln-sensitivity-anchor-metric}). Comparisons of loading deviations are meaningful for indicators whose deviations remain freely estimated in both specifications; deviations for either anchor indicator are structurally constrained in one of the two fits. Taken together, the results indicate that the dominant spatial pattern of the factor is comparatively stable, whereas the decomposition of indicator--factor associations into global and local components is more sensitive to the choice of reference indicator.

\clearpage
\newpage

\section{Prior sensitivity analysis}
\label{sec::prior-sensitivity-result}

We examined the sensitivity of the spatially varying-loading model to its prior specification by changing one prior component at a time. For each of the five components, we considered a more concentrated and a more diffuse prior, leaving the other components at their baseline settings (Table~\ref{tab:prior-grid}). The penalised complexity (PC) priors retain the tail probability $\Pr(\sigma>U)=0.05$ throughout. A smaller threshold $U$ places more prior mass near zero, whereas a larger threshold permits greater variability. For the Gaussian prior on the global loading deviations $\beta_k$, the direction is reversed: increasing the precision $\tau_\beta$ concentrates the prior around zero. The threshold $U_\delta$ is changed simultaneously for all non-anchor loading-deviation fields. This one-at-a-time analysis examines the influence of individual prior choices; it does not assess interactions between them.

\begin{table}[hb!]
\centering
\caption{Prior specifications considered in the sensitivity analysis. The PC prior tail probability is fixed at $0.05$ in every scenario; $U_\delta$ applies to all $K-1$ loading-deviation fields}
\label{tab:prior-grid}
\begin{tabular*}{0.8\textwidth}{l@{\extracolsep{\fill}}ccccc}
\toprule
Specification & $U_\eta$ & $U_\delta$ & $U_\alpha$ & $\tau_\beta$ & $U_\varepsilon$ \\
\midrule
Baseline       & 1   & 1   & 0.5 & 0.25 & 1 \\
$\eta$ tighter & 0.1 & 1   & 0.5 & 0.25 & 1 \\
$\eta$ looser  & 10  & 1   & 0.5 & 0.25 & 1 \\
$\delta$ tighter & 1 & 0.1 & 0.5 & 0.25 & 1 \\
$\delta$ looser & 1 & 10 & 0.5 & 0.25 & 1 \\
$\alpha$ tighter & 1 & 1 & 0.1 & 0.25 & 1 \\
$\alpha$ looser & 1 & 1 & 10 & 0.25 & 1 \\
$\beta$ tighter & 1 & 1 & 0.5 & 10 & 1 \\
$\beta$ looser & 1 & 1 & 0.5 & 0.05 & 1 \\
$\varepsilon$ tighter & 1 & 1 & 0.5 & 0.25 & 0.1 \\
$\varepsilon$ looser & 1 & 1 & 0.5 & 0.25 & 10 \\
\bottomrule
\end{tabular*}
\end{table}

For each fit, we recorded the deviance information criterion (DIC), the widely applicable information criterion (WAIC), and the negative mean log conditional predictive ordinate (CPO). The latter is defined in Equation~\ref{eq:neg-mean-cpo}; smaller values indicate better leave-one-out predictive performance under this measure. To compare the latent-factor surfaces, let $\hat{\boldsymbol\eta}^{\mathrm{base}}$ and $\hat{\boldsymbol\eta}^{\mathrm{scen}}$ denote posterior mean fields under the baseline and a sensitivity scenario. We computed their Pearson correlation $r$, together with

\begin{equation}\label{eq:app-sens-errors}
\begin{aligned}
\operatorname{RMSE} &= \left[\frac{1}{N}\sum_{i=1}^{N}
\left(\hat\eta_i^{\mathrm{base}}-\hat\eta_i^{\mathrm{scen}}\right)^2\right]^{1/2},\\
\operatorname{MAE} &= \frac{1}{N}\sum_{i=1}^{N}
\left|\hat\eta_i^{\mathrm{base}}-\hat\eta_i^{\mathrm{scen}}\right|.
\end{aligned}
\end{equation}

The same comparisons were applied to the posterior mean loading-deviation fields $\hat{\boldsymbol\delta}_k$, $k=2,\ldots,K$. Correlation measures agreement in the spatial pattern, whereas RMSE and MAE retain information about changes in the magnitude of the estimates.

\begin{table}[htbp]
\centering
\caption{Model-fit criteria and sensitivity of the posterior mean latent-factor surface to alternative priors. Correlation ($r$), RMSE and MAE compare each scenario with the baseline fit }
\label{tab:vuln-prior-sensitivity-fit}
\begin{tabular*}{0.8\textwidth}{l@{\extracolsep{\fill}}rrrrrr}
\toprule
Specification & WAIC & DIC & $-\overline{\log(\mathrm{CPO})}$ & $r$ & RMSE & MAE \\
\midrule
Baseline       & 5652.75 & 5860.18 & 0.96 & 1.00 & 0.00 & 0.00 \\
$\eta$ tighter & 5797.21 & 5984.37 & 0.97 & 1.00 & 0.09 & 0.07 \\
$\eta$ looser  & 5649.27 & 5857.06 & 0.96 & 1.00 & 0.00 & 0.00 \\
$\delta$ tighter & 7419.76 & 7427.82 & 1.12 & 0.89 & 1.02 & 0.83 \\
$\delta$ looser & 5512.13 & 5744.75 & 0.95 & 1.00 & 0.08 & 0.04 \\
$\alpha$ tighter & 5721.89 & 5921.96 & 0.96 & 1.00 & 0.04 & 0.03 \\
$\alpha$ looser & 5634.36 & 5843.41 & 0.95 & 1.00 & 0.01 & 0.01 \\
$\beta$ tighter & 6230.42 & 6062.29 & 0.95 & 0.99 & 1.07 & 0.91 \\
$\beta$ looser & 5706.54 & 5906.38 & 0.96 & 1.00 & 0.03 & 0.02 \\
$\varepsilon$ tighter & 5626.57 & 5834.73 & 0.95 & 1.00 & 0.01 & 0.01 \\
$\varepsilon$ looser & 5671.91 & 5877.47 & 0.96 & 1.00 & 0.01 & 0.01 \\
\bottomrule
\end{tabular*}
\end{table}

The posterior mean latent surface changed little under most alternatives (Table~\ref{tab:vuln-prior-sensitivity-fit}). Excluding the tighter $\delta$ and $\beta$ priors, correlations with the baseline were $1.00$ to the reported precision and RMSE was at most $0.09$. Strong shrinkage of the loading deviations had the largest effect on the spatial configuration of the factor: the correlation decreased to $0.89$, with RMSE $1.02$ and MAE $0.83$. It also substantially increased DIC, WAIC and the negative mean log-CPO. A tighter prior on the global loading deviations produced a comparably large change in the numerical values of the factor (RMSE $1.07$; MAE $0.91$), although its spatial pattern remained strongly correlated with the baseline ($r=0.99$).

\begin{figure}[H]
    \centering
    \includegraphics[width=\linewidth]{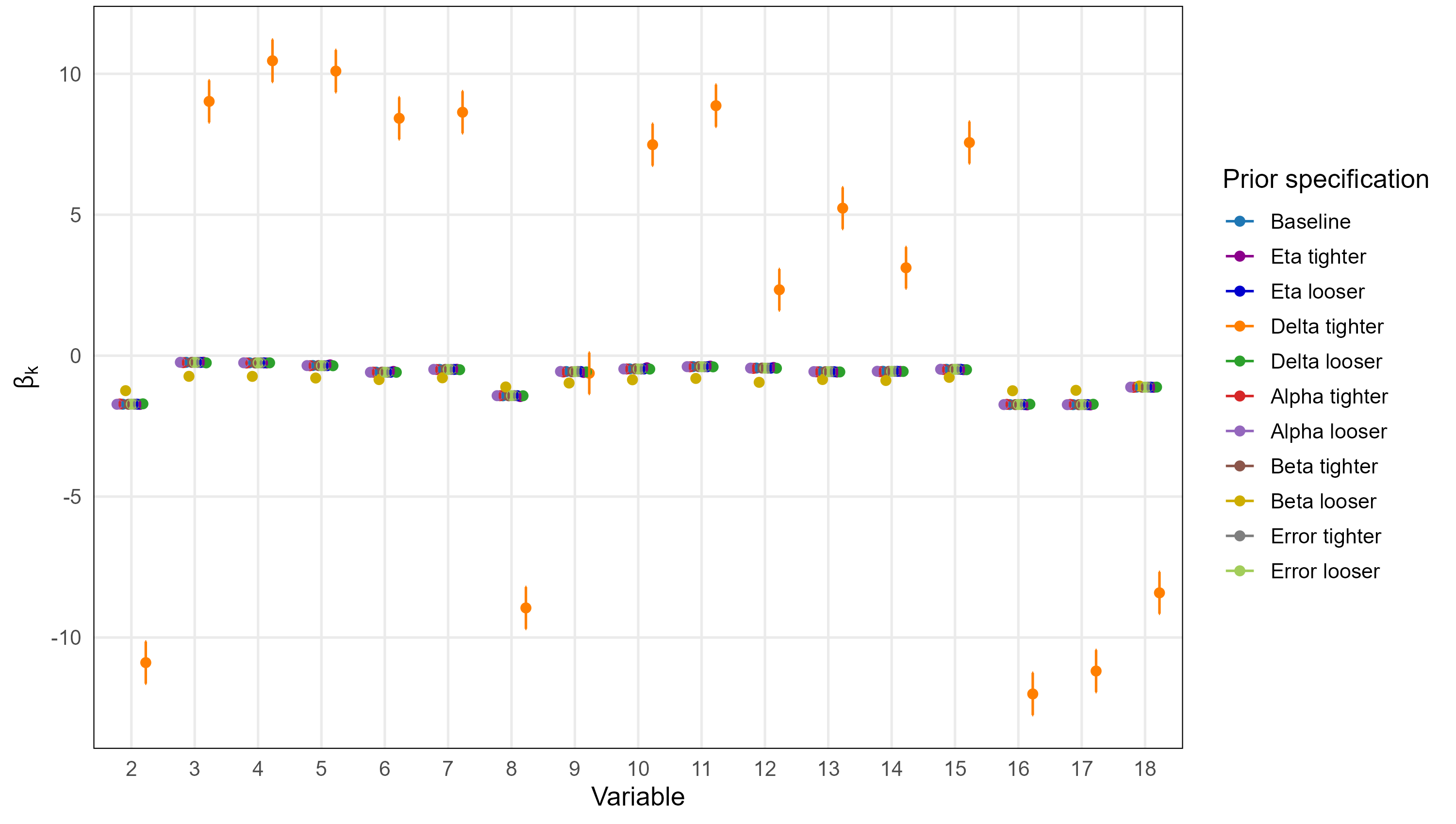}
    \caption{Prior sensitivity of the estimated global loading parameters $\beta_k$, for variables $k=2,\dots,18$. Points show posterior means and vertical bars show posterior 95\% credible intervals under the baseline and alternative prior specifications}
    \label{fig:vuln_sens_betas}
\end{figure}

\begin{figure}[H]
    \centering
    \includegraphics[width=0.99\linewidth]{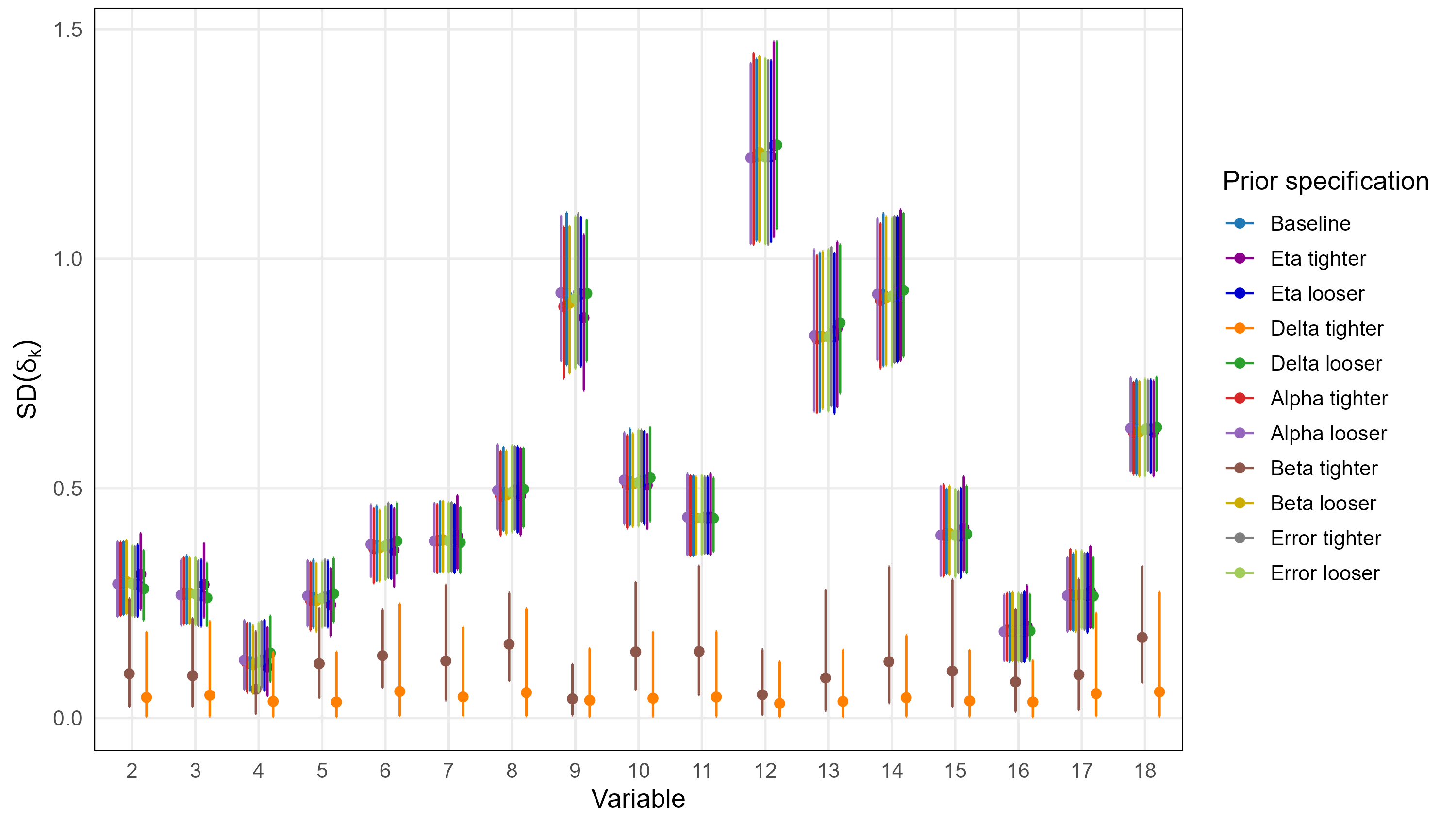}
    \caption{Prior sensitivity of the posterior standard deviations of the spatial deviation terms $\boldsymbol\delta_{k}$, for variables $k=2,\dots,18$. Points show posterior means and vertical bars show posterior 95\% credible intervals under the baseline and alternative prior specifications}
    \label{fig:vuln_sens_lambda_sd}
\end{figure}

\begin{figure}[H]
    \centering
    \includegraphics[width = 0.99\linewidth]{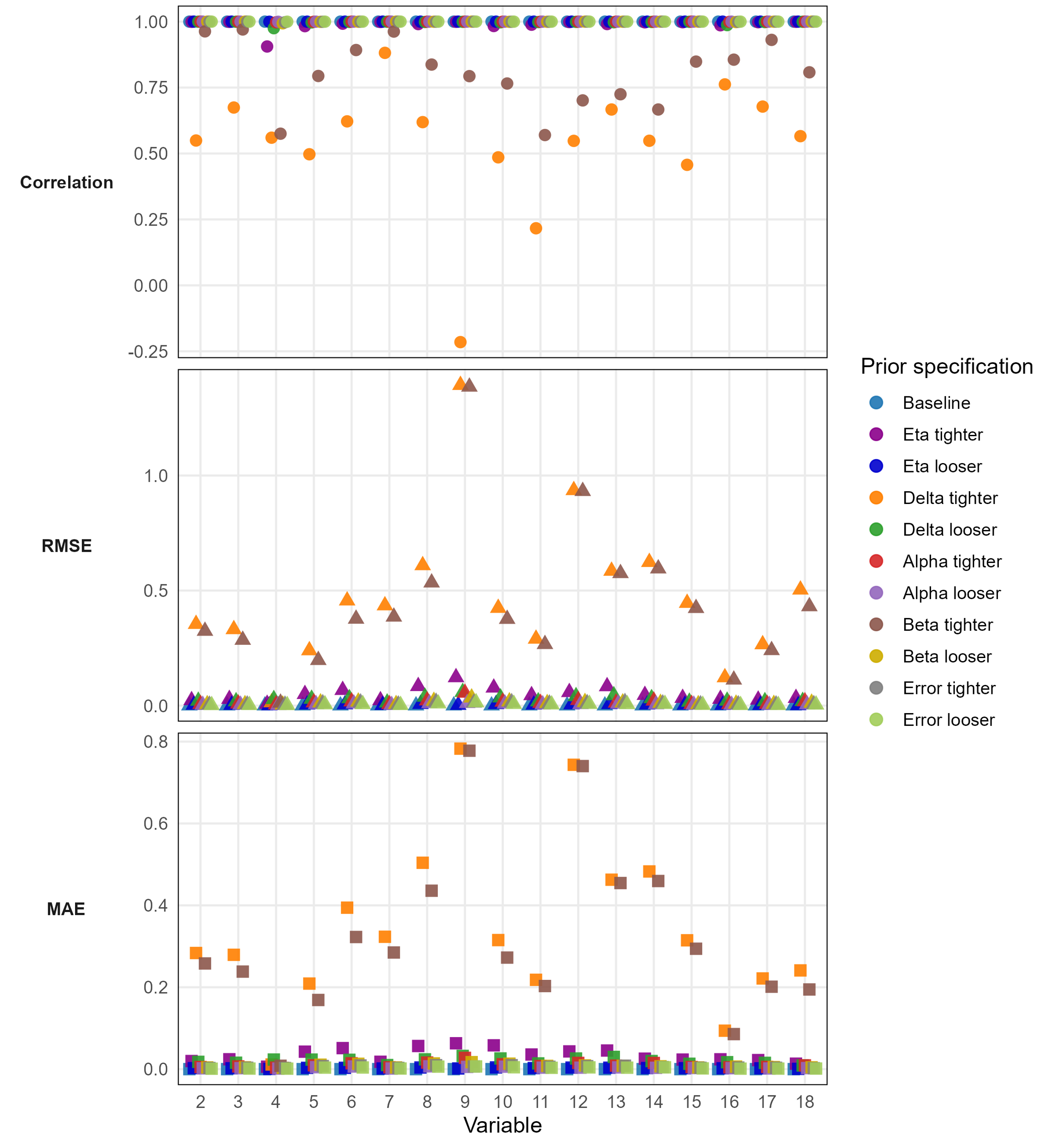}
    \caption{Sensitivity of the estimated loading-deviation fields to alternative prior specifications. For each indicator, the panels report the Pearson correlation, root-mean-squared error (RMSE), and mean absolute error (MAE) between the posterior mean loading-deviation field $\boldsymbol{\delta}_k$ under each sensitivity scenario and the corresponding baseline estimate}
    \label{fig:vuln-sensitivity-metric}
\end{figure}

Relaxing the prior on the spatial loading deviations left the latent surface close to the baseline ($r=1.00$; RMSE $0.08$) but reduced WAIC from $5652.75$ to $5512.13$ and DIC from $5860.18$ to $5744.75$. Hence, stability of the estimated spatial pattern does not imply insensitivity of model-fit criteria to the prior. Changes to the intercept and residual priors had comparatively small effects on the factor estimates. The corresponding sensitivity of the global loadings and the loading-deviation fields is reported in Figures~\ref{fig:vuln_sens_betas}, \ref{fig:vuln_sens_lambda_sd} and~\ref{fig:vuln-sensitivity-metric}.

\end{appendices}

\end{document}